\documentclass[11pt,letterpaper]{article}
\usepackage[T1]{fontenc}
\usepackage{lmodern}
\usepackage{amsmath,amssymb,amsthm,mathtools}
\usepackage[margin=1in]{geometry}
\usepackage{microtype}
\usepackage{tikz}
\usepackage[bookmarksnumbered,hidelinks]{hyperref}
\usepackage{bookmark}
\newcommand{\papertitle}{Lollipop Graphs Maximize Cover Time}
\hypersetup{pdftitle={\papertitle},
 pdfauthor={Ryan Aghazadeh},
 pdfsubject={Extremal graphs for simple random walk from a worst or stationary start}}
\newtheorem{theorem}{Theorem}
\newtheorem*{fullcover}{Theorem (Full cover)}
\newtheorem{lemma}[theorem]{Lemma}
\newtheorem{proposition}[theorem]{Proposition}
\newcommand{\E}{\mathbb E}
\newcommand{\Prob}{\mathbb P}
\newcommand{\Cmax}{C_{\max}}
\newcommand{\Cpi}{C_{\pi}}
\newcommand{\cov}{\mathrm{cov}}
\newcommand{\one}{\mathbf 1}
\definecolor{tail}{HTML}{145A72}
\tikzset{vertex/.style={circle,fill=black,inner sep=1.95pt},
  endpoint/.style={vertex,fill=tail,inner sep=2.35pt}}
\newcommand{\drawlollipop}[3][1]{%
  \pgfmathtruncatemacro{\lastvertex}{#2-1}
  \foreach \i in {0,...,\lastvertex}
    \coordinate (c\i) at ({360*\i/#2}:1);
  \foreach \i in {1,...,\lastvertex}{
    \pgfmathtruncatemacro{\previous}{\i-1}
    \foreach \j in {0,...,\previous}
      \draw[black!72,line width=.55pt] (c\i)--(c\j);
  }
  \draw[tail,line width=1.05pt] (c0)--({1+#1*#3},0);
  \foreach \i in {1,...,\lastvertex} \node[vertex] at (c\i) {};
  \node[vertex] (p0) at (1,0) {};
  \foreach \i in {1,...,#3} \node[endpoint] (p\i) at ({1+#1*\i},0) {};
}

\title{\papertitle}
\author{Ryan Aghazadeh\\[0.3em]{\normalsize Cornell University}}
\date{}
\begin{document}
\vspace*{\stretch{1}}
\noindent\begin{minipage}{\textwidth}
\let\newpage\relax
\maketitle
\let\small\normalsize
\begin{abstract}
Which connected simple graph on \(n\) vertices takes the longest to
cover by simple random walk? Feige proved that the maximum expected
cover time is asymptotic to \(4n^3/27\). A lollipop, which is a clique
with a path attached at one vertex, achieves this bound. We show
that for every \(n\ge6\) the unique maximizer is also a lollipop, with
roughly \(2n/3\) vertices in its clique. This holds whether the walk
starts at the worst vertex or from the stationary distribution.
Brightwell and Winkler proved that lollipops maximize the expected time
to hit a single vertex, and suspected that they also maximize the
expected cover time. When
\(n\equiv1\pmod 3\), two lollipops tie for the hitting time.
Which one has the larger cover time depends on how the walk starts.
From the worst vertex it is the one with the smaller clique, and from a
stationary start it is the other.

More generally, we can ask the walk to visit only a chosen subset of
the vertices. A subset of size one gives the hitting time, and the whole
vertex set gives the cover time. For every size \(r\), we find a graph
and subset that together take the longest in expectation. The answer is
again a lollipop. In fact, for \(n\ge9\) some lollipop takes longer just
to reach the end of its path than any non-lollipop takes to cover. We
also find the non-lollipop with the largest cover time and characterize
all graphs within \(o(n^2)\) steps of the maximum. The proof asks the
walk only to visit a dense part of the graph and reach one distant
vertex, and uses submodularity to bound the cost of visiting the rest.
For \(n<100\) it also uses a finite computer check. The three
main theorems are verified in Lean~4.

\end{abstract}
\end{minipage}\par
\vspace*{\stretch{4}}
\clearpage

\section{Introduction}

The cover time of a connected graph is the first time a random walk has
visited every vertex. How large can its expectation be on \(n\) vertices?
Feige~\cite{Feige} proved that the answer is \((4/27+o(1))n^3\) from a
worst starting vertex. \textbf{Lollipops} (cliques with a path attached
at one vertex) attain this asymptotically. We show that the
exact maximizer is always a lollipop, and that it is unique.

Brightwell and Winkler~\cite{BW} proved that lollipops maximize the
expected hitting time of a vertex, and suspected that the same graphs
also maximize the expected cover time. When \(n\equiv1\pmod3\), two
lollipops tie for the hitting time, and the one with the larger cover
time depends on whether the walk starts at a worst vertex or from the
stationary distribution (Figure~\ref{fig:tie}).

For any one graph, we can compute the expected cover time by dynamic
programming over the set of visited vertices and the current vertex.
When just one vertex is missing, the expected time left is the hitting time from the current
vertex to the missing one. Otherwise it is one step plus the average over
the neighbors. But there are exponentially many sets, and even more
graphs to try. How can we rule out all but one?

Let \(G\) be a connected simple undirected graph with \(n\) vertices
and \(m\) edges. At each step the walk moves to a uniformly chosen
neighbor. Write \(T_{\cov}\) for the cover time and let
\begin{alignat*}{2}
 C_x(G)&=\E_x[T_{\cov}]&\qquad&\text{(start at \(x\))},\\[6.5pt]
 \Cmax(G)&=\max_xC_x(G)&&\text{(worst start)},\\[-3.5pt]
 \Cpi(G)&=\sum_x\pi(x)C_x(G),\quad \pi(x)=\frac{\deg_G(x)}{2m}&&\text{(stationary start)}.
\end{alignat*}

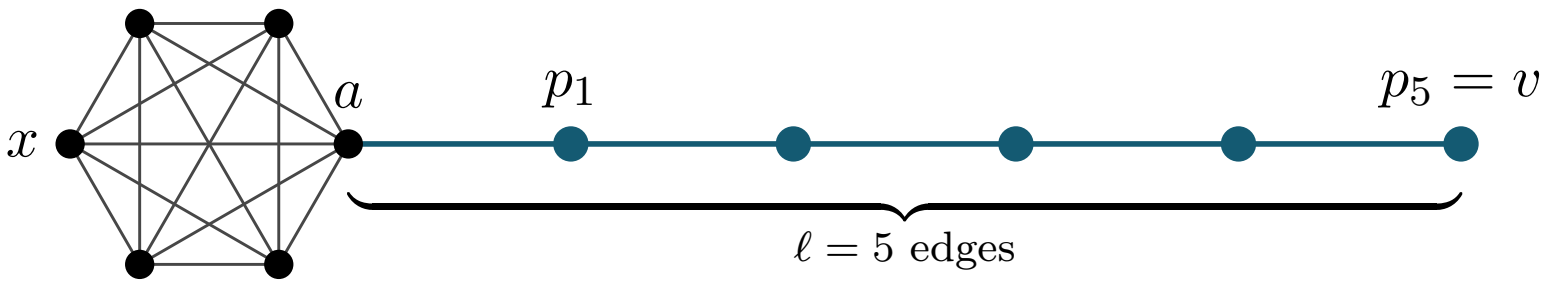
\begin{figure}[!ht]
\centering
\begin{tikzpicture}[x=.92cm,y=.92cm]
  \drawlollipop[1.6]{6}{5}
  \node[left=2pt] at (c3) {\(x\)};
  \node[above=3pt] at (p0) {\(a\)};
  \node[above=3pt] at (p1) {\(p_1\)};
  \node[above=3pt] at (p5) {\(p_5=v\)};
  \node at (5,-.62) {\(\underbrace{\hspace{7.36cm}}_{\text{\(\ell=5\) edges}}\)};
\end{tikzpicture}
\caption{The lollipop \(L(6,5)\), with an ordinary vertex \(x\), the
attachment \(a\) and the leaf \(v\).}
\label{fig:lollipop}
\end{figure}

The \emph{lollipop} \(L(k,\ell)\) consists of a clique \(K_k\) with
a path \(p_0p_1\cdots p_\ell\) attached at the vertex \(a=p_0\). Thus \(k+\ell=n\).
We allow \(k\ge2\) and \(\ell\ge0\), so paths and cliques count as
lollipops. The path has \(\ell\) edges and ends at the \emph{leaf} \(v=p_\ell\). We call the clique
vertices other than \(a\) \emph{ordinary} (Figure~\ref{fig:lollipop}).

\paragraph{Why does a lollipop take so long?}
Each time the walk is at \(a\), it steps onto the path with probability
\(1/k\), and from there it reaches the leaf before returning to \(a\)
with probability only \(1/\ell\). So it needs about \(k\ell\) visits to
\(a\). In between it usually wanders through the clique for about \(k\)
steps, which makes about \(k^2\ell\) steps in all. This is largest at
\(k=2n/3\), where it equals \(4n^3/27\). By the time the walk reaches the
leaf, it has usually seen the whole clique too.

\paragraph{What if we only visit some of the vertices?}
Suppose we choose \(r\) target vertices before the walk starts. We stop
when it has visited every target, in any order. With one target
we have the hitting-time problem and with \(n\) we have cover time.
For a set \(A\) of targets write
\[
 T_A=\min\{t\ge0:A\subseteq\{X_0,\ldots,X_t\}\},\qquad
 C_x(A)=\E_x[T_A].
\]
We maximize either \(\max_x C_x(A)\) or \(\sum_x\pi(x)C_x(A)\)
over all graphs \(G\) and sets \(A\) of \(r\) vertices.

\begin{theorem}[Target sets]\label{thm:main}
Let \(1\le r\le n\), \(b=\lfloor2n/3\rfloor\) and
\(s=\lfloor(2n+1)/3\rfloor\). Over all connected simple graphs on \(n\)
vertices and all choices of \(r\) targets, the expected time to visit
every target is maximized as follows.
\begin{itemize}\setlength{\itemsep}{2pt}\setlength{\parsep}{0pt}\setlength{\parskip}{0pt}
\item From a worst start with \(n\ge6\), take \(L(b,n-b)\).
Start at an ordinary vertex. The targets are the leaf and as many
\emph{other} ordinary vertices as possible.
\item From a stationary start with \(n\ge7\), take \(L(s,n-s)\).
The targets are the leaf and as many ordinary vertices as possible.
For \(r=1\) and \(n\in\{8,11,14\}\) use \(L(s+1,n-s-1)\) instead.
\end{itemize}
Any targets left over can go anywhere. For \(r\ge2\) the graph is unique
up to isomorphism. The maximum equals the maximum cover time exactly
when \(r\ge b-1\) and \(r\ge s\), respectively.
\end{theorem}

\begin{fullcover}
With \(b\) and \(s\) as in Theorem~\ref{thm:main}, for every
\(n\ge6\) the unique maximizing graphs up to isomorphism
are \(L(b,n-b)\) for \(\Cmax\) and \(L(s,n-s)\) for \(\Cpi\).
In the first graph the maximizing starts are exactly the ordinary vertices.
\end{fullcover}

Sericola~\cite{Sericola} gave recurrences for covering prescribed
subsets of a Markov chain and suggested studying lollipops. Here we
also maximize over the graph.

\paragraph{Why six vertices?}
For \(3\le n\le5\) the path has the largest expected cover time from
either start. With five vertices, a path of two edges leaves room for just a
triangle. A sixth vertex turns the triangle into \(K_4\), and then the
lollipop \(L(4,2)\) beats the path.
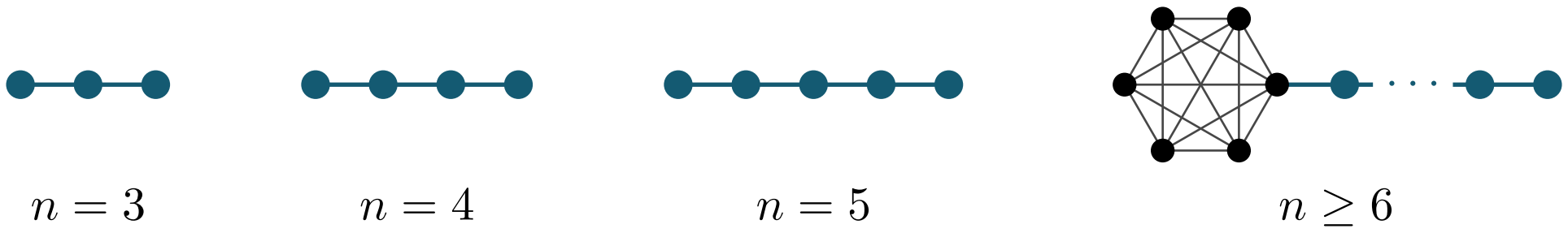
\begin{center}
\begin{tikzpicture}
 \begin{scope}[xshift=0cm]
  \draw[tail,line width=1pt] (0,0)--(1.1,0);
  \foreach \i in {0,...,2} \node[endpoint] at (.55*\i,0) {};
  \node[anchor=base] at (.55,-1.1) {\(n=3\)};
 \end{scope}
 \begin{scope}[xshift=2.4cm]
  \draw[tail,line width=1pt] (0,0)--(1.65,0);
  \foreach \i in {0,...,3} \node[endpoint] at (.55*\i,0) {};
  \node[anchor=base] at (.825,-1.1) {\(n=4\)};
 \end{scope}
 \begin{scope}[xshift=5.35cm]
  \draw[tail,line width=1pt] (0,0)--(2.2,0);
  \foreach \i in {0,...,4} \node[endpoint] at (.55*\i,0) {};
  \node[anchor=base] at (1.1,-1.1) {\(n=5\)};
 \end{scope}
 \begin{scope}[xshift=9.6cm]
  \foreach \i in {0,...,5} \coordinate (d\i) at ({360*\i/6}:.62);
  \foreach \i in {1,...,5}{\pgfmathtruncatemacro{\h}{\i-1}\foreach \j in {0,...,\h} \draw[black!72,line width=.5pt] (d\i)--(d\j);}
  \draw[tail,line width=1pt] (.62,0)--(1.4,0) (2.05,0)--(2.82,0);
  \node[tail] at (1.725,0) {\(\cdots\)};
  \foreach \i in {1,...,5} \node[vertex] at (d\i) {};
  \node[vertex] at (.62,0) {};
  \foreach \x in {1.17,2.27,2.82} \node[endpoint] at (\x,0) {};
  \node[anchor=base] at (1.1,-1.1) {\(n\ge6\)};
 \end{scope}
\end{tikzpicture}
\end{center}
From a worst start \(L(4,2)\) takes about \(32.4\) steps and the path takes
\(31\). From a stationary start with only two targets, the path still wins at
\(n=6\). This is why Theorem~\ref{thm:main} asks for \(n\ge7\) there.

\paragraph{Which non-lollipop takes the longest to cover?}
Removing a single clique edge from the best lollipop preserves the
leading term \(4n^3/27\), so there are many close contenders.

Let \(A(k,\ell)\) be obtained from \(L(k,\ell)\) by deleting the
clique edge \(ax\) between the attachment and one ordinary vertex.
Let \(C\) be either \(\Cmax\) or \(\Cpi\). Write \(B_n\) for its largest
value on a lollipop with \(n\) vertices, and \(N_n\) for its largest value
on any other connected simple graph with \(n\) vertices.

\begin{samepage}
\begin{theorem}\label{thm:other}
For every \(n\ge7\), the graph attaining \(N_n\) is unique up to
isomorphism. For \(\Cmax\) it is \(A(s,n-s)\) with
\(s=\lfloor(2n+1)/3\rfloor\), and for \(\Cpi\) it is \(A(t,n-t)\) with
\(t=\lceil2n/3\rceil\). In the first graph \(x\) is the unique worst start.
In both cases \(B_n-N_n=2n/3+O(1)\).
\end{theorem}

\end{samepage}
For some \(n\) the clique here is one vertex larger than in the full
cover theorem. On the way from \(a\) to the leaf, the walk crosses each clique
edge \(\ell\) times in each direction on average, so deleting an edge loses exactly
\(2\ell\) steps of hitting time. A larger clique has a shorter path and
loses less. When the two best lollipops are nearly tied, this puts the
larger clique ahead. The theorem fails at \(n=6\), as we show in
Section~\ref{sec:small}.

What if we only want to come within \(o(n^2)\) steps of the maximum?
Changing the best clique size by \(u\) loses about \(nu^2\) steps, and each
missing clique edge loses about \(2n/3\). So we can change the size by
\(o(\sqrt n)\) and delete \(o(n)\) edges. No other graphs come this close.

\begin{theorem}[Stability]\label{thm:stability}
For a sequence of connected simple graphs \(G_n\) of order \(n\),
we have \(B_n-C(G_n)=o(n^2)\) if and only if, for all sufficiently
large \(n\), \(G_n\) is obtained from \(L(k,n-k)\) by deleting \(d\)
clique edges, where
\[
 k=2n/3+o(\sqrt n),\qquad d=o(n).
\]
\end{theorem}

For such a graph \(C(L(k,n-k))-C(G_n)=2d(n-k)+O(d)\) by Lemma~\ref{lem:missing}.

\paragraph{Proof structure.}
On a lollipop, a walk that has visited both the clique and the leaf has seen
the whole path. So covering the lollipop comes down to two tasks,
visiting every clique vertex and reaching the leaf. How much of this survives in a graph with
shortcuts or branches? There we give the walk two similar tasks,
visiting a dense core and reaching a distant tip. Submodularity bounds
what it costs to visit the remaining vertices too, as we show in
Section~\ref{sec:tools}. For every \(n\ge9\) and every
non-lollipop \(G\) on \(n\) vertices, there is a lollipop \(L\) on \(n\) vertices with
\begin{alignat*}{3}
 \Cmax(G)&<\max_x{}&&\E_x[\text{time to hit the leaf of }L]&&\le\Cmax(L),\\
 \Cpi(G)&<&&\E_\pi[\text{time to hit the leaf of }L]&&\le\Cpi(L).
\end{alignat*}
In both lines the second inequality holds
simply because we cannot cover \(L\) without visiting its leaf. By the first,
just reaching the leaf of \(L\) takes longer than covering all of \(G\).
So \(G\) cannot win for any number of targets, since we can always make
the leaf of \(L\) a target.

Section~\ref{sec:structure} shows that for every \(n\ge100\), every graph that comes close
is a clique with few edges missing and a path attached. In
Section~\ref{sec:race} we count the steps still needed after the first visit to the
leaf. This rules out the missing edges and tells us which lollipop is best.
Section~\ref{sec:below} treats smaller \(n\). There we also pair the two
tasks on one walk, which leaves a finite calculation.

\paragraph{Methodology and verification.}
Generative AI assisted the research and preparation of this paper, as
described in the AI methodology statement at the end.

The companion release~\cite{LollipopLean} contains a Lean verification
of all of our theorems, described in Section~\ref{sec:lean}.

\section{Counting steps in a closed walk}\label{sec:tools}

For the sake of counting, we now consider the graph to be directed, replacing each edge by two
directed edges, one in each direction. This gives \(2m\) directed edges. Surprisingly, any walk that ends where it started crosses all of them equally often on
average. So we can count its steps by watching just one of them.

A \emph{stopping rule} tells us when to stop the walk using only what has happened so far.

\begin{lemma}\label{lem:crossings}
Let \(\sigma\) be a stopping rule with \(\E[\sigma]<\infty\) and
\(X_\sigma=X_0\) almost surely. For every directed edge \(uv\), the number
\(N_{uv}(\sigma)\) of steps from \(u\) to \(v\) by time \(\sigma\) satisfies
\begin{equation}\label{eq:crossings}
 \E[N_{uv}(\sigma)]=\frac{\E[\sigma]}{2m}.
\end{equation}
\end{lemma}

\begin{proof}
We decide whether to stop before the walk chooses its next neighbor.
So whenever it leaves \(u\), each neighbor is equally likely, and all
edges out of \(u\) have the same expected count \(c(u)\).
This is true for \emph{any} stopping rule with \(\E[\sigma]<\infty\).
Now use that the walk ends where it started. It leaves each vertex
as often as it enters it. Taking expectations gives
\[
 \deg(u)c(u)=\sum_{v\sim u}c(v).
\]
So \(c(u)\) is the average of \(c\) over the neighbors of \(u\). Where \(c\)
is largest, every neighbor must have the same value, so by connectivity
\(c\) is constant. Summing over the \(2m\)
directed edges proves the formula.
\end{proof}

\paragraph{Round trips.}
Write \(T_y\) for the first visit to \(y\) and \(H(x,y)=\E_x[T_y]\) for the expected
time to hit \(y\) from \(x\). By \eqref{eq:crossings}, the number of times that a trip from \(x\) to \(y\) and back crosses each
directed edge is on average
\[
 \rho(x,y)=\frac{H(x,y)+H(y,x)}{2m}.
\]
We use \(\rho\) as a distance between vertices. Chandra et al.~\cite{CRRST} showed that it is the
\emph{effective resistance} between \(x\) and \(y\) when each edge has unit resistance, although we do not use that term.

\paragraph{Reverse an unfinished walk.}
Going from $x$ to $y$ can take much longer than coming back. To compare the two, we count how often
a walk leaves a vertex before it stops.

Let $A$ be a set of targets, and stop once the walk has visited all of them. Write $c_A(i,z)$ for the expected number of times
that a walk from $i$ leaves $z$ in any one direction before then. We claim that $c_A(i,z)=c_A(z,i)$.

Take any route from $i$ to $z$ that still misses a target. Running it backwards misses the same target.
Also, the probability of following it and then leaving $z$ in a given direction is the product of $1/\deg$ over all the vertices along the way,
including both ends. This is the same in reverse, so adding over all routes proves the claim.

A stationary walk starts at $i$ with probability $\deg(i)/(2m)$. So before finishing $A$ it leaves $z$ in each direction on average
\[
 \sum_i\frac{\deg(i)}{2m}\,c_A(i,z)=\frac1{2m}\sum_i\deg(i)\,c_A(z,i)=\frac{C_z(A)}{2m}
\]
times, since the last sum counts every step of a walk from $z$.

\paragraph{Which direction takes longer?}
Write $H_\pi(y)=\sum_x\pi(x)H(x,y)$ for the expected time to hit $y$ from a stationary start.
Start a stationary walk, go to $y$ and then on to $x$. On average it takes $H_\pi(x)$ steps to reach $x$ for the first time.
The rest is a closed walk that contains every departure from $x$ before we reached $y$ and none after.
By reversal there are $H(x,y)/(2m)$ of these in each direction, so by \eqref{eq:crossings} the rest takes $H(x,y)$ steps. Thus
\[
 H_\pi(y)+H(y,x)=H_\pi(x)+H(x,y).
\]
So \textbf{the difference between the two directions is the difference between the two expected hitting times from
a stationary start}. Together with $H(x,y)+H(y,x)=2m\rho(x,y)$ this gives
\begin{equation}\label{eq:tel}
 H(x,y)=m\rho(x,y)+\tfrac12(H_\pi(y)-H_\pi(x)).
\end{equation}

For a walk from $x$ that stops at $y$, write $c_{xy}(z)$ for the expected number of times that it leaves $z$ in any one direction.
On a round trip the expected counts out and back add up to $c_{xy}(z)+c_{yx}(z)=\rho(x,y)$.

\subsection{A path attached to a graph}

Call an edge $xy$ a \textbf{bridge} if removing it disconnects the graph. Walk from $x$ until we reach $y$, then until we are back at $x$.
We may wander on either side, but we cross the bridge exactly once each way, so $\rho(x,y)=1$. Then on average we cross every other edge once in each direction too,
and leave each vertex as many times as its degree. The way back stops at $x$, so all the
steps from vertices on the side of $x$ come on the way out. Thus \textbf{the mean time
to cross a bridge is the sum of the degrees on the starting side}.

On an attached path every edge is a bridge, so we can add up these times along the way.
Let \(p_0p_1\cdots p_\ell\) be a path attached to a connected graph \(B\) at the vertex \(a=p_0\), and let \(v=p_\ell\). Write $M=2m-2\ell$ for the sum of degrees in $B$ without the path. On average it takes $M+2j-1$ steps to cross $p_{j-1}p_j$ on the way out and
$2(\ell-j)+1$ on the way back. Summing gives
\begin{equation}\label{eq:pathhits}
 H(p_s,a)=s(2\ell-s),\qquad H(p_s,v)=M(\ell-s)+\ell^2-s^2 .
\end{equation}
From a vertex $i\in B$ the walk has to reach $a$ first, so $H(i,v)=h_i+H(a,v)$ with $h_i=H(i,a)$.

The path consists of $\ell$ bridges, so $\rho(a,v)=\ell$. Thus on a round trip from $a$ to $v$ the walk crosses every edge
$\ell$ times in each direction on average. The way back stops at $a$, so all the steps inside $B$ come on the way out.
Finally, \eqref{eq:tel} and \eqref{eq:pathhits} give $H_\pi(v)-H_\pi(a)=H(a,v)-H(v,a)=M\ell$.

\subsection{Submodularity of the adjusted cover time}\label{sec:adjusted}

Suppose we already require visits to both ends of a six-edge path.
Adding the middle vertex as a target costs nothing. What if we add
a leaf one edge off the middle instead? We will bound the extra cost
by how much longer the route through that target is.

From start \(i\), let \(\sigma_A\) be the time of first entry into \(A\),
\(T_A\) the time of covering it and \(Y_A=X_{T_A}\) the last discovery.
Set $T_\varnothing=0$, $Y_\varnothing=i$ and $H(i,A)=\E_i[\sigma_A]$.
The ordinary mean \(C_i(A)\) has diminishing returns~\cite[Proposition~8]{Clark}.
On each walk the extra time to include \(x\) is \([T_x-T_A]_+\),
which cannot increase as \(A\) grows. Here \([u]_+=\max(u,0)\).

For a single target $x$, \eqref{eq:tel} says that the expected time is $m\rho(i,x)$ plus a correction, which
depends on how hard the start and the last vertex are to hit. The first part is a distance. So we take out the correction and
count in units of $m$ steps. Let
\begin{equation}\label{eq:adjusted}
 Q_i(A):=\frac{C_i(A)}m+\frac{H_\pi(i)-\E_i[H_\pi(Y_A)]}{2m}.
\end{equation}

Then a single target costs exactly the distance $\rho(i,x)$. We call $Q_i(A)$ the \emph{adjusted cover time} of $A$.

\paragraph{The cost of another target.}
On a tree the start and the required vertices specify a smallest subtree. Adding a target can only cost us the part
of its path outside this subtree, in adjusted units. What can we use instead of the subtree when $G$ has cycles?

Draw a spanning tree of $G$ uniformly at random. Give each of its edges the length $1/c$, where $c$ is the number of
edges of $G$ crossing the cut that it makes. Let $F_G(U)$ be the expected length of the smallest subtree containing $U$.
A bridge always adds one, while an edge in a cut with many crossing edges adds little. Write $A+i=A\cup\{i\}$.
\begin{lemma}[Submodularity]\label{lem:add}
For each start \(i\) and all \(A\subseteq B\),
\begin{equation}\label{eq:ordinary}
 \boxed{\frac{C_i(B)-C_i(A)}{2m}\le Q_i(B)-Q_i(A)=\E_i[Q_{Y_A}(U)]
        \le F_G(B+i)-F_G(A+i),}
\end{equation}
where \(U\) is the set of targets in \(B\) still unseen when we finish \(A\).
Moreover \(Q_i\) is submodular. That is, adding a target \(x\) increases
\(Q_i(B)\) by at most as much as it increases \(Q_i(A)\).
\end{lemma}

The equality holds because all that is left after $A$ is to visit $U$ from $Y_A$, and the corrections at $Y_A$ cancel.
Thus \textbf{new targets cost at most the length they add to the subtree}. When $G$ is a tree this is exactly the rule above.

\paragraph{Counting forests instead.}
We can also find $F_G$ without drawing a tree. Give each spanning forest with exactly two components weight
$1/\tau(G)$, where $\tau(G)$ counts spanning trees. Then $F_G(U)$ is the total weight of forests with vertices of $U$ on both
sides. Indeed there are $c$ ways to restore a crossing edge to a forest, so we count the forest in $c$ trees at length $1/c$.
Thus a forest counts on the right of \eqref{eq:ordinary} only if all old targets and the start are on one side and a new target is on the other.

\begin{proof}[Proof of Lemma~\ref{lem:add}]
Fix a target $x\notin B$. For nonempty $U$ let
\[
 \Delta_x(U)=F_G(U+x)-F_G(U)
\]
be \textbf{the length that $x$ adds}. This is the weight of the forests with all of $U$ opposite $x$.

\textbf{What does $\Delta_x$ count?} Walk from $i$ to $x$. In a uniform spanning tree, let $z$ be the point nearest $x$ on the smallest subtree containing $U$. Then
\begin{equation}\label{eq:onemark}
 \Delta_x(U+i)=\E_{\rm tree}[c_{ix}(z)],\qquad \Delta_x(\{i,z\})=c_{ix}(z),\qquad \Delta_x(\{i\})=\rho(i,x).
\end{equation}
To see this, take a forest keeping $U$ opposite $x$ and count the crossings toward $x$ minus the crossings back. The total is one if $i$ is on
the side of $U$ and zero otherwise, so over all forests we get $\Delta_x(U+i)$. Now count one edge at a time.
Restore an edge $uw$ with $w$ on the side of $x$. In each tree these edges form the path from $z$ to $x$, and each contributes $c_{ix}(u)-c_{ix}(w)$ on average.
We never leave $x$, so along the path only $c_{ix}(z)$ remains. The other two are the cases $U=\{z\}$ and $z=i$, since the way back never leaves $i$.
So $\Delta_x(U+i)$ is how many times we still expect to leave $z$ in any one direction on the way to $x$, averaged over the trees.

\textbf{Count the departures still to come.} Walk until we finish $B$, keeping
$\Delta_x(U+X_t)$, where $U$ is the set of targets in $B$ still unseen at time $t$. Between discoveries $z$ stays the same, and \textbf{walking can only use up departures}. A discovery changes nothing since we stand
there. If we see $x$, keep the value at zero. So it can only fall on average.

At $T_B$ the value is $\rho(Y_B,x)$ if $x$ is still unseen, and
zero otherwise. By \eqref{eq:adjusted} its mean is exactly $Q_i(B+x)-Q_i(B)$,
since only a final trip to $x$ can be needed. The value starts at $\Delta_x(B+i)$ and can only fall on average, so
\[
 \frac{C_i(B+x)-C_i(B)}{2m}\le
 Q_i(B+x)-Q_i(B)\le \Delta_x(B+i),
\]
using $H(z,x)\le 2m\rho(z,x)$ on the left. Sum over additions
to obtain \eqref{eq:ordinary}.

For submodularity, start over at $T_A$. If we have already seen $x$, it costs nothing.
Otherwise it costs at most $\Delta_x(U+Y_A)$ with $U$ still to visit, by \eqref{eq:ordinary}, and exactly $\Delta_x(\{Y_A\})$ with nothing else to visit.
The second is at least as much, since fewer vertices must stay together. Average over the walk up to $T_A$.
\end{proof}
Taking $A=\varnothing$ and $B=V$ recovers the spanning-tree bound~\cite{AKLLR}.
Indeed each two-component forest extends to a tree, so $F_G(V)\le n-1$.

\section{Reducing the choice of graph}\label{sec:structure}

Suppose some graph \(G\) takes less time to cover than some lollipop \(L\) takes to
hit its leaf. Then we can discard \(G\) for \emph{every} number of
targets: make the leaf of \(L\) a target.

We will discard every graph outside two families, the lollipops and the lollipops with one clique edge deleted. Then we compare the two families.
For the second we take \(L(k,\ell)\) with \(k\ge4\) and \(\ell\ge1\). A clique with one edge missing is still two-connected, so these graphs are never lollipops
and give a lower bound on \(N_n\). The first step, for $n\ge100$, is to show that all edges outside a dense part of the graph form a single path.

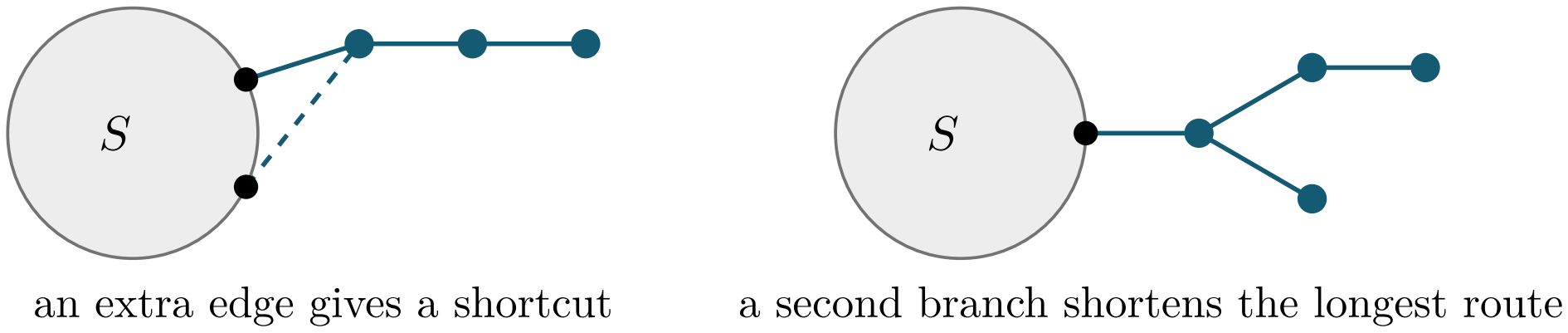
\begin{figure}[!ht]
\centering
\begin{tikzpicture}[x=.95cm,y=.95cm]
  \begin{scope}
    \draw[black!55,fill=black!7,line width=.7pt] (0,0) circle (1.05);
    \node at (-.15,0) {\(S\)};
    \draw[tail,line width=1.05pt] (.95,.45)--(1.9,.75)--(2.85,.75)--(3.8,.75);
    \draw[tail,dashed,line width=1.05pt] (.95,-.45)--(1.9,.75);
    \foreach \x/\y in {.95/.45,.95/-.45} \node[vertex] at (\x,\y) {};
    \foreach \x/\y in {1.9/.75,2.85/.75,3.8/.75} \node[endpoint] at (\x,\y) {};
    \node[font=\small] at (1.6,-1.45) {an extra edge gives a shortcut};
  \end{scope}
  \begin{scope}[xshift=6.6cm]
    \draw[black!55,fill=black!7,line width=.7pt] (0,0) circle (1.05);
    \node at (-.15,0) {\(S\)};
    \draw[tail,line width=1.05pt] (1.05,0)--(2,0)--(2.95,.55)--(3.9,.55);
    \draw[tail,line width=1.05pt] (2,0)--(2.95,-.55);
    \node[vertex] at (1.05,0) {};
    \foreach \x/\y in {2/0,2.95/.55,3.9/.55,2.95/-.55} \node[endpoint] at (\x,\y) {};
    \node[font=\small] at (1.6,-1.45) {a second branch shortens the longest route};
  \end{scope}
\end{tikzpicture}
\begin{minipage}{.86\textwidth}
\caption{What can be attached to the dense core \(S\) besides a single
path. On the left \(\ell=3\) and one extra edge (dashed) gives \(X=1\). On
the right \(\ell=4\) and \(X=0\), but no tip is four edges from the core.}
\label{fig:core}
\end{minipage}\vspace{-6pt}
\end{figure}

What can keep the walk busy for so long? We look for a dense set
of vertices where the walk can spend most of its time and ask
how far it can get from this set. Figure~\ref{fig:core} shows the
two ways to lose distance.\looseness=-1

Write \(E(U)\) for the set of edges with both ends in \(U\), and let
\[
 \alpha=\max_{|U|\ge2}\frac{|E(U)|}{|U|-1}
\]
be the largest \textbf{density} of a set of vertices. A tree has density $1$, and a clique with $k$ vertices has density $k/2$.
Let the \textbf{core} \(S\) be a smallest set with density \(\alpha\), and write $G[S]$ for the graph formed by its vertices and the edges between them.

The core has $k=|S|$ vertices and $e=|E(S)|$ edges. With $q=k-1$, it misses $d=kq/2-e$ edges of a clique, so $\alpha=k/2-d/q$.
Outside the core there are $\ell=n-k$ vertices and $N=m-e$ edges. We need at least $\ell$ edges to connect these vertices to the core,
so $N=\ell+X$, where $X\ge0$ counts the \textbf{extra edges}.\looseness=-1

The core is connected, since otherwise one of its components has higher density. For \(k\ge3\)
every core vertex has more than \(\alpha\) neighbors in the core, since
deleting it leaves a smaller set, which has lower density.\looseness=-1

\subsection{Counting the cuts and sweeping the core}\label{sec:cuts}
We need three facts about the core.
\begin{enumerate}\setlength{\itemsep}{2pt}\setlength{\parsep}{0pt}\setlength{\parskip}{0pt}
\item Every cut that splits it crosses at least $t$ of its edges.
\item A trip between two of its vertices takes at most $K$ steps inside the core on average.
\item Visiting all of its vertices has adjusted length at most $\delta H_q$.
\end{enumerate}
Outside the core we need just one number $w$, which bounds how much
the rest of the graph can add.

Choose $y$ maximizing $H_\pi(y)$ over all vertices. We call it the tip,
even if it belongs to $S$.

\textbf{How much can the exterior cost?} Assume $\alpha>1$ for now.
Once we have covered $S$, by \eqref{eq:ordinary} we only pay for cuts that keep all of $S$ on one side. For these cuts
we can merge $S$ into a single \textbf{supernode} $o$, keeping parallel edges and discarding loops. This can only raise the weight of such a cut (Appendix~\ref{app:core}).
The graph $G'=G/S$ has $\ell+1$ vertices and $\ell+X$ edges. By Section~\ref{sec:adjusted} each edge
of a random spanning tree costs $1/c$, where $c$ edges cross its cut. On a tree
these add up to $\ell$. \textbf{Every extra edge crosses at least one of the cuts and
makes it cheaper.} No set is denser than $S$, so many extra edges cannot all share a
few cuts. Let
\[
 w=\ell-\frac{X}{\min\{\alpha,1+X,2(\alpha-1)\}}.
\]
Appendix~\ref{app:core} shows that $F_{G'}(V')\le w$.

Every cut splitting $S$ crosses at least $t=\max\{q-d,1+\lfloor\alpha\rfloor\}$
internal edges. Indeed the clique had at least $q$ across the cut.
Also the two sides together span strictly fewer than $\alpha(q-1)$
edges, since at least one is a proper set of size at least two.

Restoring an internal edge across a forest cut splitting $S$
gives at least $t$ choices. There are at most $q$ internal edges
to delete in any tree. Thus for every $s\in S$, $Q_s(S)\le F_G(S)\le q/t$.

\paragraph{A stopwatch for the core.}
Count a step on the stopwatch if both ends lie in $S$. How long does a
trip inside the core take? We first show that it cannot be too short.

\textbf{Every trip takes some time.} On a trip from $a$ to $s$, suppose we watch some of the edges. If every cut separating $a,s$ crosses at
least $t$ watched edges, the expected number $L_{as}$ of watched
steps satisfies
\begin{equation}\label{eq:return}
 \boxed{L_{as}\ge t^2\rho(a,s)^2.}
\end{equation}
The mean count out of a vertex falls from $\rho(a,s)$ at $a$ to zero at $s$, and every
level in between cuts at least $t$ watched edges. A trip with few watched steps
cannot account for the whole drop (Appendix~\ref{app:core}). In the core we watch the internal
edges. This lets us bound the cost of going out by subtracting the cost of coming back.

\begin{lemma}\label{lem:dense}
Let $K=e\delta$, where $\delta=2/k$ if $d=0$, and otherwise
\[
 \frac1\delta=\max\left\{\frac{t^2}e,\ \frac{k(t+1)-2d}{2(k+1)}\right\}.
\]
For distinct $s,x\in S$ we have $\rho(s,x)\le\delta$ and $L_{sx}\le K$.
\end{lemma}
\begin{proof}
Orient the pair so that $L_{sx}\ge L_{xs}$. Then
$r=\rho(s,x)=(L_{sx}+L_{xs})/(2e)\le L_{sx}/e$. By \eqref{eq:return},
$L_{sx}\le2er-t^2r^2\le e^2/t^2$.
This is the first bound. The second is better when few edges are missing.
We arrive at $x$ only once, so the counts of its core neighbors sum to at most one.
What about the vertices that are not adjacent to $x$? Call a vertex \emph{high} if its count is above the average over the core, and \emph{low} otherwise.
\textbf{On average the walk crosses from high to low at most once more than it crosses back.}
In a complete core, leaving some vertices far more often than the average would need many more
crossings than that, and only the $d$ missing edges can make up the
difference. Appendix~\ref{app:core} does the count.
\end{proof}
For one deletion $t=k-2$ and this is just $\delta=2/(k-2)$.

\textbf{Erase a zero.} Fix the entire walk. Write down how long we
still have to wait for each unseen target and watch the average.
It falls by one per step. At a discovery we erase a zero, which
raises the average. If $r$ targets remain, the jump is the new
average divided by $r+1$. The average ends at zero, so
\[
 \boxed{\text{cover time}=\text{initial average wait}
                         +\text{sum of the jumps}.}
\]
For example, with discovery times $2,5,8$ the initial average is
$5$. The jumps are $3/2$ at each of the first two discoveries.

The same is true if a step can count for any amount, even a negative one, since every wait still changes by the same amount between discoveries.

In particular, if the average wait is $1$ whenever targets remain, then visiting
$h>0$ targets costs $H_h=\sum_{r=1}^h1/r$.

\textbf{Sweep the core.} Use this on the adjusted clock. Subtract the change in $H_\pi/2$
from each step and divide by $m$. The mean wait from $u$ to $x$ is then
$\rho(u,x)\le\delta$. The initial average and the jumps thus give
$Q_s(S)\le\delta H_q$. For orders below 100, Appendix~\ref{app:finite}
counts the actual steps of a sweep.

\subsection{The cost of returning}\label{sec:sweep}
A walk from $i$ has three parts. It enters the core, sweeps it, and then visits whatever is left outside.
We already know how to bound the sweep. What do the other two parts cost?

\textbf{Charge each cut once.} In each two-component forest of $G'=G/S$
let $U$ be the side away from $o$, $D$ the sum of its degrees and $\beta=1/\tau(G')$ the forest weight.
If we start in $U$, we have to cross this cut to get into the core. Otherwise we can only pay for it after the sweep. So we never pay for the same cut twice.
\begin{itemize}\setlength{\itemsep}{2pt}\setlength{\parsep}{0pt}\setlength{\parskip}{0pt}
\item If $i\in U$, we pay $D\beta$ to get into the core. Until entry at $a_i=X_{\sigma_S}$ the walk cannot tell the graphs apart.
By \eqref{eq:onemark} it leaves a vertex $z$ outside the core $c_{\sigma_S}(i,z)=\sum_{U\ni i,z}\beta$ times in each direction, and summing with degrees counts every step.
\item If $i\notin U$, we pay $m\beta$ to cover what is left outside. By \eqref{eq:ordinary} and merging, only the cuts
that keep $S+i$ on one side can still count after we cover $S$.
\end{itemize}
Call the total $Z_i$. For the tip $y$ write
\[
 h:=\sum_{U\ni y}\beta=\rho_{G'}(y,o),\qquad
 H:=\sum_{U\ni y}D\beta=H(y,S),
\]
both zero if $y\in S$. We have $H\ge h^2$ by \eqref{eq:return} and $h\le\operatorname{dist}(y,S)$
by removing edges off a shortest path (Appendix~\ref{app:core}), with equality when $G'$ is a tree.

From the first vertex $s=a_i$ in $S$ the adjusted sweep costs $mQ_s(S)$, and by \eqref{eq:ordinary} the cuts above already pay for the adjusted time after it.
To recover ordinary time, by \eqref{eq:adjusted} we add $\frac12(H_\pi(z)-H_\pi(s))$, where $z$ is the last vertex we discover. Since $H_\pi$ is largest at $y$, by \eqref{eq:tel} this is at most $\frac12(H(s,y)-H(y,s))$.
On the way from the tip to $s$ \textbf{we have to reach $S$ first}, so $H(y,s)\ge H$ and
\begin{equation}\label{eq:direct}
 C_i(V)\le Z_i+\E_i\bigl[mQ_s(S)+\tfrac12(H(s,y)-H)\bigr].
\end{equation}

\textbf{Back to the tip.} Walk from $y$ until we enter $S$ at $a_y$, then back to $y$.
We leave $y$ only before we enter $S$, on average $h$ times in each direction, so by \eqref{eq:crossings} the whole trip takes
$H+\E[H(a_y,y)]=2mh$ steps. From any $s\in S$ we can go to an independent copy of $a_y$ first, which takes at most $2m\delta$ steps.
Thus $H(s,y)\le2m\delta+2mh-H$.

If at least half the edges lie in $S$, then $D\le m$ in every cut and $Z_i\le mw$. Since $H\ge h^2$,
\begin{equation}\label{eq:height}
 C_i(V)\le m\bigl(w+h+\max_{s\in S}Q_s(S)+\delta\bigr)-h^2 .
\end{equation}

\subsection{How much can the walk afford to save?}\label{sec:large}

We compare every graph with the same number, $\Theta=4n^3/27-n^2/4$. This is a little less than the time that the best lollipops
take to hit their leaf, so we can discard every graph with a smaller cover time.

\begin{proposition}\label{prop:common}
Let \(n\ge100\). If \(\Cmax(G)\ge\Theta\), all edges outside \(G[S]\) form a single
path starting in \(S\). Moreover \(k\ge60\), \(d<k\) and
\(1/3<\ell/k<2/3\). Along any such sequence \(\ell/k\to1/2\).
\end{proposition}

Why is $\Theta$ small enough? Take $j=\lceil2n/3\rceil$. Even if a clique edge is missing and we start from stationarity,
the time to hit the leaf on $A(j,n-j)$ is at least
\begin{equation}\label{eq:benchmark}
 (j(j-1)-2)(n-j)\ge4n^3/27-2n^2/9-5n/3>\Theta
\end{equation}
by $H_\pi(v)=H_\pi(a)+M\ell$, since rounding costs at most $n$
in $j^2(n-j)$.
So the proposition covers the best non-lollipop, and every graph that wins for
some number of targets. Restoring the edge gives the same lower bound on $B_n$.

\begin{proof}
Let $W=\ell+(q-X)/\alpha$. For $\alpha>1$ the two cut bounds give
$F_G(V)\le q/t+w\le W$.
For a tree $F_G(V)=W=n-1$. Thus $C_i(V)\le2mW$ by \eqref{eq:ordinary}.
Since $m+\alpha W=(n-1)(1+\alpha)$, the arithmetic--geometric mean inequality gives
\[
 \Theta\le2mW\le\frac{(n-1)^2(1+\alpha)^2}{2\alpha},
 \qquad \frac{8n}{27}<\frac{2\Theta}{(n-1)^2}\le\alpha+2+1/\alpha .
\]
Comparing at $\alpha=n/4+2$ shows
$\alpha>n/4+2$ for $n\ge100$. Thus $k\ge2\alpha>n/2+4$,
$k\ge55$ and $q-\ell>7$. Hence $N\le\alpha\ell<e$.

\paragraph{Give the lost length to the clique.}
A shortcut adds an edge, but it also makes the exterior cheaper. Which effect wins?
We only pay for a path of length $w$, so compare with the lollipop that has this path and a clique of size
$\hat k=n-w$. These numbers can be fractions, since all we do is put them into the formula
$\hat k(\hat k-1)w+w^2$ for the time to hit the leaf from the attachment. For example, one extra edge takes $w$ from $\ell$ to $\ell-1/2$.
The clique gains half a vertex, which is worth about $k/2$ edges, while \textbf{our graph only gained one}.

With $z=w-\hat k/2$, this hit exceeds $\Theta$ by at most $\hat k^2/3-\hat kz^2/2$.
After allowing for the sweep, Appendix~\ref{app:core} shows that if $\Cmax(G)\ge\Theta$ then
\begin{equation}\label{eq:losses}
 \underbrace{\hat kz^2/2}_{\mathclap{\text{wrong clique size}}}\mkern18mu+\mkern18mu
 \underbrace{(2w-\hat k/2)d}_{\text{missing edges}}+
 \underbrace{\bigl[(\ell-w)(\hat k+k-3)-2X\bigr]w}_{\text{shortcuts}}+
 \underbrace{(w-h)(m-w-h)}_{\text{branches}}\le 4\hat k^2/9 .
\end{equation}
A branch, a shortcut or at least $\hat k$ missing edges would force a total of at least $\hat k(\hat k-6)/2>4\hat k^2/9$.

Thus \textbf{the exterior is a single path}. Then $w=\ell$ and $\hat k=k$, so
$d<k$ and $|\ell-k/2|\le\sqrt{8k/9}<k/6$.
So \(1/3<\ell/k<2/3\) and \(\ell/k\to1/2\). Since \(n<5k/3\), also \(k>60\).
\end{proof}

\section{A race against the leaf}\label{sec:race}

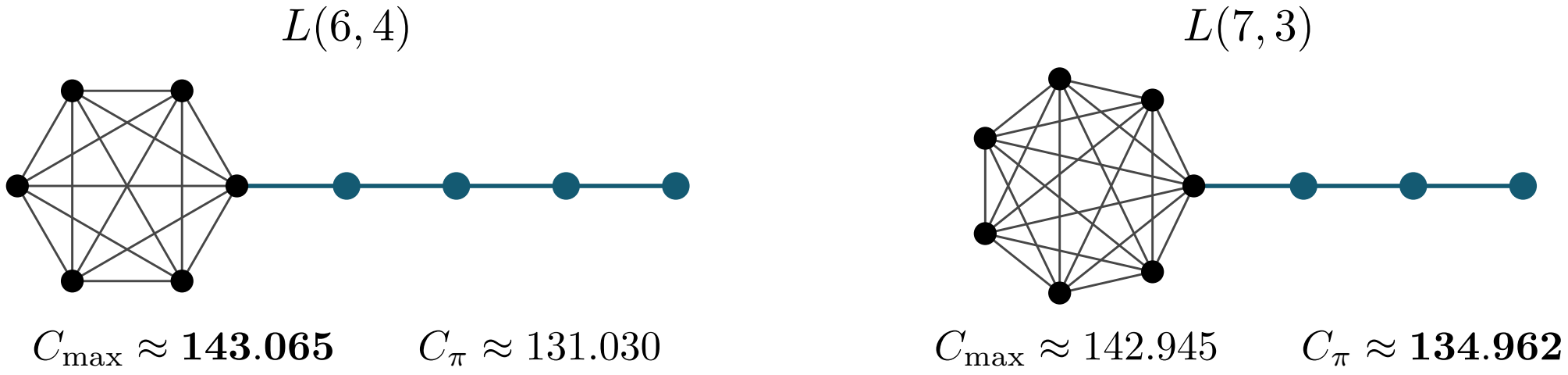
\begin{figure}[!ht]
\centering
\begin{tikzpicture}[x=.93cm,y=.93cm]
  \begin{scope}[xshift=-1.86cm]
    \drawlollipop{6}{4}
    \node at (2,1.43) {\(L(6,4)\)};
    \node[font=\small] at (2,-1.48)
      {\(\Cmax \approx \mathbf{143.065}\qquad \Cpi\approx 131.030\)};
  \end{scope}
  \begin{scope}[xshift=6.25cm]
    \drawlollipop{7}{3}
    \node at (1.5,1.43) {\(L(7,3)\)};
    \node[font=\small] at (1.5,-1.48)
      {\(\Cmax\approx 142.945\qquad \Cpi\approx \mathbf{134.962}\)};
  \end{scope}
\end{tikzpicture}
\caption{Both walks take \(141\) steps on average to reach the leaf from
an ordinary vertex. The smaller clique gives the larger worst-start
cover time, while the larger clique wins from stationarity. Values are
rounded to three decimals.}
\label{fig:tie}
\end{figure}

From an ordinary vertex of \(L(k,\ell)\) with \(\ell\ge1\) the mean
time to hit the leaf is \(k(k-1)\ell+\ell^2+k-1\)~\cite{BW,CS}.
How should we split the $n$ vertices between the clique and the path? In Figure~\ref{fig:tie} two different \textbf{splits} have exactly the same hitting time. To tell the lollipops apart we need to know exactly what remains when we reach the leaf.

\paragraph{Which vertices should be targets?}
On a lollipop with a tail, suppose a set of at least two targets meets the path $\{a,p_1,\ldots,v\}$. Keep all ordinary targets
and replace all targets on the path by $v$.
If there was no ordinary target, add one. Visiting $v$ and an ordinary vertex
\textbf{forces the walk to see the entire path}. So on every walk the new target set
takes at least as long, and we can place any spare targets on ordinary vertices first.

A single target $p_s$ on the path is on the way to $v$ or to an ordinary vertex, so from a known start we can require that vertex instead.
From stationarity \eqref{eq:tel} and \eqref{eq:pathhits} give
$H_\pi(v)-H_\pi(p_s)=(\ell-s)(M+2s)$.

\subsection{How much work remains at the leaf?}\label{sec:prices}

Start a second clock when the walk first reaches the leaf \(v\).
Every discovery before then counts, but every step before then is
free on this clock. If the walk gets to \(v\) last, the clock reads
zero. Write $R_i$ for its mean from $i$ and $R_\pi$ from a stationary start.
What does it still have to pay for? Only the targets we have
\textbf{not yet seen}, and the trip back along the path to reach them.

Let \(L=L(k,\ell)\) with \(\ell\ge1\), and let $q=k-1$. The degrees inside the clique add up to $M=kq$, and all degrees of $L$ add up to
$2m_0=M+2\ell$. Let $\eta=\ell/k$ and $\kappa=q+2\eta$. Once the walk has seen the leaf, it takes $\kappa H_h$ steps to find $h$ ordinary targets
from an ordinary vertex, as we show in the proof of Lemma~\ref{lem:prices}.

We abbreviate $H_\pi(v)$ to $H_\pi$. The ordinary and stationary hits are
\[
 H_*=M\ell+\ell^2+q,\qquad H_\pi=M\ell+h_\pi,\qquad
 h_\pi=\frac{q^3+(4\ell^3-\ell)/3}{2m_0}.
\]
Indeed an ordinary vertex takes $q$ steps in mean to reach $a$.
Averaging $h_i$ using \eqref{eq:pathhits} gives $h_\pi$.

The targets are the leaf and a set $J$ of $j$ ordinary vertices. Let $r_j$ be the average of the wait $R_i$ over the clique $S$, and let $\gamma_j$ be the extra wait at the attachment,
\begin{equation}\label{eq:unseen}
 r_j=\frac1k\sum_{i\in S}R_i,\qquad \gamma_j=R_a-r_j.
\end{equation}

\begin{lemma}\label{lem:prices}
Let \(\Lambda=k\ell+1\) and \(r_0=0\). On \(L\), for \(1\le j\le q\), these are determined by
\begin{equation}\label{eq:prices}
 j(r_j-r_{j-1})=\gamma_j,\qquad
 r_j+\Lambda\gamma_j=\ell^2+2\eta+\kappa H_j .
\end{equation}
The mean time to visit the targets is
\[
 \begin{array}{c@{\qquad}c@{\qquad}c}
 \text{Start}&\text{Leaf alone}&\text{Leaf and }j\ge1\text{ ordinary vertices}\\ \hline
 \text{Ordinary, not a target}&H_*&H_*+r_j\quad(j\le q-1)\\
 \text{Stationary}&H_\pi&H_\pi+r_j+(\ell^2+2\eta)\gamma_j/\kappa\quad(j\le q).
 \end{array}
\]
\end{lemma}

\begin{proof}
\textbf{Before the leaf every step is free.} So at any vertex that is not a target, the wait is the average of the waits at its neighbors.
How do the waits in the clique compare with their average $r_j$?
\begin{itemize}\setlength{\itemsep}{2pt}\setlength{\parsep}{0pt}\setlength{\parskip}{0pt}
\item \emph{Ordinary vertices that are not targets.} The neighbors of such a vertex $i$ are the other $q$ clique vertices. The waits in the whole clique add up to $kr_j$, so $qR_i=kr_j-R_i$. Thus $R_i=r_j$.
\item \emph{Ordinary vertices that are targets.} We cross such a vertex off when we start there. This leaves $j-1$ targets, and the same argument gives $r_{j-1}$.
\item \emph{The attachment.} Its wait is $r_j+\gamma_j$ by \eqref{eq:unseen}.
\end{itemize}
So the $j$ targets are below the average by $r_j-r_{j-1}$ each, and $a$ is above it by $\gamma_j$. \textbf{These have to balance}, which is the first formula.

\textbf{Step onto the path.} The neighbors of $a$ in the clique are lower by $k\gamma_j$ in total, so
the step onto the path raises the wait by $k\gamma_j$. Every further step raises it by the same amount, since each inner vertex is the average of its two neighbors. Thus
\begin{equation}\label{eq:bridge}
 R_{p_s}=r_j+(1+ks)\gamma_j,\qquad R_v=r_j+\Lambda\gamma_j .
\end{equation}
From stationarity, the edge ends in the clique average to $r_j$ and the $2\ell$ ends on the path
to $\frac12(R_a+R_v)$. This gives $r_j+(\ell^2+2\eta)\gamma_j/\kappa$ since $\ell^2+2\eta=\eta(\Lambda+1)$.

\textbf{At the leaf the clock starts.} With $h>0$ ordinary targets left, the wait is $\kappa H_h$ at an ordinary vertex and $2\eta$ more at $a$.
To check this, we show that every step lowers the wait by one on average.

From an ordinary vertex, a step to any of the $h$ targets lowers the wait by $\kappa/h$, and the step to $a$ raises it by $2\eta$.
Over the $q$ neighbors this adds up to $\kappa-2\eta=q$, which is one per neighbor.
From $a$ the wait starts $2\eta$ higher, so over the $q$ neighbors in the clique it goes down by $\kappa+2\eta q=q+2\ell$. This pays for a step to each of them, and for one trip onto the path and back, which takes $2\ell$ steps on average.

From $v$ it takes $\ell^2$ steps to reach $a$, so $R_v=\ell^2+2\eta+\kappa H_j$. This is the second formula.
\end{proof}

\textbf{How much can the second clock cost?}
By \eqref{eq:prices}, $(j\Lambda+1)\gamma_j=j\Lambda\gamma_{j-1}+\kappa$ for $j\ge2$,
so \textbf{$\gamma_j$ is a weighted average of $\gamma_{j-1}$ and $\kappa$}. Since $\eta<\gamma_1=\eta+\kappa/(\Lambda+1)<\kappa$, it increases and stays below $\kappa$.
The $j$th target adds at most $\gamma_j/j$, since $(\Lambda+1)\gamma_j>\kappa$. In particular both rows of the lemma increase strictly.

Suppose $k\ge60$ and $1/3\le\eta\le2/3$. Then even from the leaf the wait is short, $R_v<4k\ell/5$ (Appendix~\ref{app:edges}).
Thus $\gamma_j<4/5$ by \eqref{eq:bridge}, and adding up the first formula gives
\begin{equation}\label{eq:clockbounds}
 r_j\le\gamma_jH_j<H_q,\qquad R_\pi\le\frac{\gamma_j}{\kappa}R_v<k/2 .
\end{equation}
So \textbf{the second clock adds less than $k/2$ steps}. When we move a vertex from the path into the clique, the time to hit the leaf
usually changes by more than that.

\paragraph{Can the worst start be on the path?}
From $p_s$ with $s>0$ we reach the leaf $s(M+s)\ge M+1$ steps sooner than from $a$, by \eqref{eq:pathhits}. Even if we
\textbf{forget everything we saw before the leaf}, the rest takes at most $R_v$ with every ordinary vertex as a target.
This is below $k\ell<M-q$, so from $p_s$ we finish more than $k$ steps sooner than from $a$.
Now take the first step from $a$. Since $a$ is not a target, this step saves one on average, so over all its neighbors the savings add up to $\deg(a)\le k$.
The step onto the path alone saves more than that, so \textbf{some neighbor in the core must be a worse start}. For full cover the ordinary
vertices and $v$ already force a visit to $a$.

\subsection{What changes when an edge is missing?}\label{sec:missingcounts}

By Proposition~\ref{prop:common} the remaining graphs may still miss some clique edges. Each missing edge lowers $M$ by two, so by \eqref{eq:pathhits}
the trip from the attachment to the leaf gets shorter by exactly $2\ell$ steps. Can the walk make up for this anywhere else?
\textbf{It wins back fewer than five steps per missing edge.}

Delete \(d\) clique edges to obtain \(G\). We call such a graph \textbf{damaged}. For \(k\ge60\) and \(d<q/2\) the
\(k\) vertices still form the core. Their density exceeds \((k-1)/2\),
beating every proper subset, and path vertices add at most one edge each.
\begin{lemma}\label{lem:missing}
Let \(k\ge60\), \(1/3\le\ell/k\le2/3\) and \(1\le d<k\).
If the \(k\) vertices form a core as in Section~\ref{sec:structure}, then for either starting rule
\[
 |C(G)-C(L)+2d\ell|<5d,\qquad C(G)<C(A)\quad\text{unless }G\cong A,
\]
where \(A=A(k,\ell)\). Its unique worst start is \(x\), and
\begin{equation}\label{eq:deletion}
 \bigl|\Cmax(A)-(\Cmax(L)-2\ell+2)\bigr|<1/5,\qquad
 \bigl|\Cpi(A)-(\Cpi(L)-2\ell+1)\bigr|<1/5 .
\end{equation}
In particular \(C(L)-2\ell<C(A)<C(L)\).
\end{lemma}

The proof is in Appendix~\ref{app:edges}. Where do these few steps come from?

It may take longer to reach $a$. If only $ax$ is missing, this takes two steps more from $x$ and one
more from every other ordinary vertex. This is where the $2$ and the $1$ in \eqref{eq:deletion} come from, and it makes $x$ the unique worst start.
There may also be more work left at the leaf. To bound this, keep predicting the wait as if no edge were missing.
A missing edge would have led to a new target only \textbf{between the first visits to its two ends}, so it changes little.
If $d\ge2$, winning back fewer than $5d$ steps already loses to a single deletion, since $2(d-1)\ell>5d$.

\subsection{Moving one vertex into the clique}\label{sec:rounding}

\begin{proof}[\underline{Proof of Theorems~\ref{thm:main} and~\ref{thm:other} for \(n\ge100\)}]
By Proposition~\ref{prop:common} and Lemma~\ref{lem:missing},
it suffices to compare target sets on $L$ and full cover on $A$, which
bounds every damaged graph at its split.

On $L$ covering just the clique takes longest from the leaf, and even from there it takes less than $k\ell$ steps on average, as we saw after Lemma~\ref{lem:prices}.
Hitting the leaf takes longer than that under either starting rule,
so the targets should be the leaf and as many ordinary vertices as possible. Every worst start is ordinary, and a known start does not need to be a target.
Thus the two rows of Lemma~\ref{lem:prices} increase up to $q-1$ and $q$ ordinary targets, which already force full cover.

At every such split, restoring the edge in $A$ gains at least
$2\ell-11/5>k/2$ steps. By \eqref{eq:clockbounds} we lose less than
$k/2$ by then erasing every target except the leaf. So \textbf{one
target on $L$ beats full cover on any damaged graph at its split}.

\paragraph{Which split?}
Compare $L(k,\ell)$ with $L(k+1,\ell-1)$. We mark everything on the second graph with a prime, so $H_*'$ is the time to hit its leaf
from an ordinary vertex. When we move from the first graph to the second, the time to hit the leaf changes by
\begin{equation}\label{eq:split}
 H_*'-H_*=q\,\boxed{(2n-3k-2)}\,,\qquad
 H_\pi'-H_\pi=k\,\boxed{(2n-3k-1)}+h_\pi'-h_\pi .
\end{equation}
\textbf{If the boxed number is not zero, it decides which graph is better.} It is an integer, so its term is at least $q$ in magnitude. Everything else
adds up to less.
\begin{itemize}\setlength{\itemsep}{2pt}\setlength{\parsep}{0pt}\setlength{\parskip}{0pt}
\item The correction $h_\pi'-h_\pi$ has magnitude below three, since
$2m'_0(h_\pi'-h_\pi)=q(3k-2h_\pi)-4\ell(\ell-1)$ is the difference
of two numbers between $0$ and $3kq$, using $0<h_\pi<3k/2$.
\item The targets other than the leaf add less than $(k+1)/2$ on either graph.
\item If we compare damaged graphs, the deletions change the difference by $2$, with an error below $2/5$.
\end{itemize}
The total is less than $3+(k+1)/2+2+2/5<q$.

\textbf{What if the boxed number is zero?}
Now $2\ell=k+2$ from an ordinary start or $2\ell=k+1$ from stationarity.
The hits tie in the first case. In the second the smaller clique leads by
less than $1/3$. Its path is one edge longer, and the extra wait at the attachment is larger.
For $j\ge1$ ordinary targets on both graphs, Appendix~\ref{app:edges} shows
\[
 1/k<\gamma_j-\gamma'_j<3/(2k).
\]
Summing with weights $1/j$ gives a lead below $1/8$ from an ordinary start.
The larger clique may get one extra target. By the bound on the $j$th target in Section~\ref{sec:prices} this adds less than
$1/k$ to each of $r'_j$ and $\gamma'_j$, so \textbf{the first target alone already pays for it}.
From stationarity the return from the leaf adds about one step to the lead.
Appendix~\ref{app:edges} bounds the total by $0<C(L)-C(L')<8/5$ for full cover
and gives the same strict bounds whenever there are at least two targets.
Deletion therefore reverses the result, gaining more than $2-2/5=8/5$.

\textbf{Where do we stop?} Keep moving vertices into the clique while the boxed number is positive. If it reaches zero, move one more vertex on the damaged graphs but not on the lollipops.
The only tie is between the two lollipops when the leaf is the only target and we start from an ordinary vertex.
So the winning clique sizes from a worst start and from stationarity are \(b,s\) for the lollipops and
\(s,t\) for the damaged graphs. All intermediate splits stay in the
range of Lemma~\ref{lem:missing}.

The full-cover gap is \(2n/3+O(1)\), since completing the best
deletion leaves us within \(8/5\) steps of the best intact graph.
\end{proof}

When two lollipops tie for the hitting time, the gap between their cover times is about {\setlength{\fboxsep}{2pt}\fbox{$\frac94\,\frac{\log n}{n}$}} steps from a worst start,
but about $2n/3$ steps from stationarity (Appendix~\ref{app:edges}).

\begin{proof}[\underline{Proof of Theorem~\ref{thm:stability}}]
In either direction we eventually have the core and split of
Lemma~\ref{lem:missing}, allowing $d=0$. Indeed a loss of $o(n^2)$ gives
$\Cmax(G_n)\ge C(G_n)>\Theta$ by \eqref{eq:benchmark}, so
Proposition~\ref{prop:common} applies. Conversely $k\sim2n/3$ and
$d=o(n)$ give $d<q/2$, so $S$ is still the core.

At a fixed split the loss is $2d\ell+O(d)$ by Lemma~\ref{lem:missing}.
By Lemma~\ref{lem:prices} and \eqref{eq:clockbounds}, intact full cover
costs $k^2\ell-k\ell+O(n)$, with an extra $\ell^2$ from a worst start.
Since $k\sim2n/3$, the quadratic terms differ from the winner's by $o(n^2)$.
Rounding the winning split costs $O(n)$ in the cubic, so Appendix~\ref{app:core} gives
\[
 B_n-C(G_n)=(k+n/3)(k-2n/3)^2+2d\ell+o(n^2).
\]
Both leading terms are nonnegative, giving the equivalence.
\end{proof}

\section{Orders below 100}\label{sec:below}

At smaller orders the estimates of Section~\ref{sec:structure} are not sharp
enough on their own. Here we also pair the two tasks, covering the core and
reaching the tip, on the same walk. This leaves a finite calculation.

\subsection{Two tasks on one walk}\label{sec:pairing}

Start at the middle vertex \(o\) of the path below. To cover it the
walk has to visit both \(x\) and \(y\).
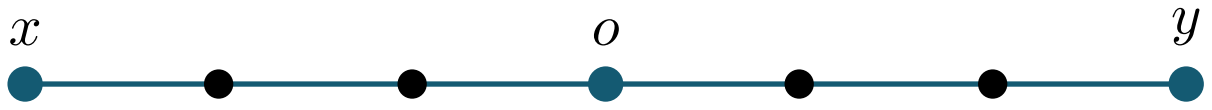
\begin{center}
\begin{tikzpicture}[x=1.28cm,y=.72cm]
 \draw[tail,line width=1pt] (0,0)--(6,0);
 \foreach \i in {1,2,4,5} \node[vertex] at (\i,0) {};
 \foreach \i/\lab in {0/x,3/o,6/y}
    \node[endpoint,label=above:\(\lab\)] at (\i,0) {};
\end{tikzpicture}
\end{center}
We could wait for the walk to hit \(x\) and return to \(o\), then wait
for it to hit \(y\) and return to \(o\). Each round trip takes \(36\)
steps on average, so this gives an upper bound of \(72\).

But what if the walk has already visited \(y\) fifteen times while we
were waiting for it to hit \(x\)? Our schedule still charges for a
fresh trip to \(y\).

Imagine keeping two checkboxes beside the \emph{same} walk.
\begin{center}
\(\square\) Visit \(x\) and return to \(o\).
\qquad
\(\square\) Visit \(y\) and return to \(o\).
\end{center}
Check each box the first time its task finishes. Now pay for half of each
wait. \textbf{Until the first check we have paid for every step exactly once.}
After that we are paying for only half of the walk. At the first check we
are back at \(o\), so even if we forget all our progress the unfinished trip
takes at most \(36\) more steps on average. We have paid \(36\) and owe at
most \(18\), which gives \(54\).

We can stop as soon as we hit the second tip. The last trip back to
\(o\) would take nine steps on average, leaving \(45\). This is exact. It
takes nine steps on average to reach either tip and another \(36\) to reach
the other.

\paragraph{When both boxes are checked.}
On the path the two tasks take equally long, so we paid for half of each wait. Covering the core and reaching the tip may take very different
amounts of time, so now we choose how much of each wait to pay for. Let $B$ be the set of targets, and let $S\subseteq B$ be nonempty. The two tasks are to cover $S$ and to hit
a target $y$ maximizing $H_\pi$ in $B$. Pay a share $\theta$ of the first wait and $1-\theta$ of the second.
With $A=S\cup\{y\}$, $\Delta F=F_G(B+i)-F_G(A+i)$ and $0\le\theta\le1/2$,
\begin{equation}\label{eq:race}
 \boxed{\begin{aligned}
 C_i(B)\le{}&\underbrace{\theta C_i(S)+(1-\theta)H(i,y)}_{\text{our shares of the two waits}}
 \quad+\quad\underbrace{m\Delta F}_{\mathclap{\text{the other targets}}}\\
 &+\max\Bigl\{\underbrace{\theta\max_{s\in S}H(s,y)}_{\text{if }y\text{ comes last}},\
 \underbrace{\tfrac12C_y(B)+(\tfrac12-\theta)C_y(S)}_{\text{if }y\text{ comes first}}\Bigr\}.
 \end{aligned}}
\end{equation}
The first line is what we pay along the way, and the maximum is what we may still owe.

At the second check, let $U$ be the targets in $B$ still unseen. By \eqref{eq:ordinary}, $m\Delta F$ pays for $mQ_{Y_A}(U)$ on average,
which is at least \textbf{half of the expected time that is left}. What do we still owe?
\begin{itemize}\setlength{\itemsep}{2pt}\setlength{\parsep}{0pt}\setlength{\parskip}{0pt}
\item If $y$ finishes last (including a tie), then $Y_A=y$. Since $H_\pi$ is largest at $y$, \eqref{eq:adjusted} gives $mQ_y(U)\ge C_y(U)$, which pays for all of it.
  We owe only a share $\theta$ of the trip from $S$ to $y$.
\item If $y$ finishes first, we owe $1-\theta$ until $T_S$ and at most half
  thereafter. This is half the wait from $T_y$ to $T_B$ plus a share
  $\tfrac12-\theta$ from $T_y$ to $T_S$. Forget visits before $T_y$ to get the second bound.
\end{itemize}

\subsection{Pairing the core with a distant vertex}\label{sec:all}

We return to the core \(S\), the tip \(y\) and the notation of Section~\ref{sec:structure}.
As before, we compare every graph with one number for each starting rule. At orders $9$ through $99$ let $\Theta_{\max}$ and $\Theta_\pi$ be the cover times of the two graphs
in Theorem~\ref{thm:other}, which are lollipops with one clique edge deleted. We show that every graph outside our two families loses to both.

\begin{proposition}\label{prop:finite}
Let \(9\le n\le99\). Suppose \(G\) is neither a lollipop nor obtained from
some \(L(k,\ell)\) with \(k\ge4\) and \(\ell\ge1\) by deleting one clique
edge. Then \(\Cmax(G)<\Theta_{\max}\) and \(\Cpi(G)<\Theta_\pi\).
\end{proposition}
\textbf{When should we stop the walk?} We can stop once the core is covered, which gives \eqref{eq:direct}, or once we have also seen the tip, which gives \eqref{eq:race}. As on the path,
we choose $\theta$ to make the two possible remainders equal if we can.
Appendix~\ref{app:finite} bounds the time $C_s(S)$ to sweep the core and the time $H(s,y)$ to reach the tip.
This leaves explicit formulas in $k,d,\ell,X$ and the distance $h$ between the tip and the supernode.

Simpler bounds settle all but $26{,}333$ choices of $k,d,\ell,X$. For each of the rest we cut the possible
values of $h$ into intervals. On every interval the program \texttt{core\_comparison.py} checks in exact arithmetic
that one of the two stops proves both inequalities.

\subsection{Completing the finite comparison}\label{sec:small}

Through order eight \texttt{all\_eight.py} finds the mean time for every target set on every
connected graph. From nine through 99, Proposition~\ref{prop:finite} leaves just the lollipops and the single
deletions, which \texttt{family\_targets.py} compares. It also shows that \textbf{even the best deletion takes less time to cover than the best lollipop takes to hit its leaf}, under both starting rules.
Thus no non-lollipop wins for any number of targets.
Both programs use exact arithmetic and are described in Appendix~\ref{app:finite}.

\paragraph{What goes wrong at six vertices?}
Theorem~\ref{thm:other} starts at $n=7$. At six vertices \(A(4,2)\) still maximizes
\(\Cmax\) among non-lollipops, but its two ordinary vertices
other than \(x\) tie for the worst start. From stationarity a
triangle with paths of lengths one and two attached at different
vertices wins. Its mean is \(79593/2860\), exceeding that of
\(A(4,2)\) by \(2293/12012\) steps.

\paragraph{How many targets give the full cover time?}
On the winning lollipop the leaf and every ordinary vertex can come last, since deleting any one of them leaves a connected graph.
So each of them has to be a target, except a known start. These also suffice, since they already force the walk to see the whole path.
This gives $b-1$ and $s$ targets, respectively.

This completes the proofs of
Theorems~\ref{thm:main} and~\ref{thm:other}.

\section{Formal verification in Lean}\label{sec:lean}

The companion Lean development~\cite{LollipopLean} proves
Theorems~\ref{thm:main}, \ref{thm:other} and~\ref{thm:stability} and the full cover theorem.
It follows the same route as this paper.

The proofs are in \texttt{CoverTime/AbsoluteMax/}, and
\texttt{PaperAllOrders.lean} brings the main statements together. For
Theorem~\ref{thm:main} it proves the maximum for every number of targets, the uniqueness of the
graph for \(r\ge2\), and exactly when the maximum equals the maximum cover time. The
maximizing starts are in \texttt{PaperFullStarts.lean}. In
Theorem~\ref{thm:other} the gap is within four steps of \(2n/3\) for \(n\ge100\), and the
error \(O(d)\) after Theorem~\ref{thm:stability} is at most \(5d\) for all sufficiently large \(n\).
\texttt{PaperSplitAsymptotics.lean} proves the two asymptotic gaps in Appendix~\ref{app:edges}.

For \(n<100\) the proof uses finite checks, and Lean verifies that passing each check
implies the claimed bound. The checks are evaluated by
\texttt{native\_decide}, so this part also relies on Lean's compiler. The
proofs for \(n\ge100\), the asymptotic gaps and stability use only Lean's
standard axioms.

\begin{samepage}
From the root of the release, fetch Mathlib, build the proofs and audit
their axiom dependencies with
\begin{verbatim}
lake exe cache get
lake --wfail build
\end{verbatim}
The programs for Sections~\ref{sec:all} and~\ref{sec:small} are in the accompanying \texttt{supplement.zip}.
\end{samepage}

\section*{AI methodology}
OpenAI's Codex and Anthropic's Claude assisted with
mathematical exploration and proof development, counterexample searches,
Lean formalization, computational checks, and manuscript preparation.
Their use influenced the constructions and arguments throughout the paper.
The scope of the Lean verification is described in Section~\ref{sec:lean}.
The author takes responsibility for all content.

\paragraph{Acknowledgments.}
Thanks to Jon Kleinberg for suggesting the question of covering only a subset of the vertices.

\clearpage
\appendix
\section{The core and the exterior}\label{app:core}

\paragraph{Counting drops along the walk.}
Start at $i$ and use a stopping rule $\sigma$ with $\E_i[\sigma]<\infty$. Let $c(u)$ be the mean number of departures from $u$ in any one direction.
Give each vertex a value $f(u)$ and write $\Delta f=f(u)-f(v)$ on each edge $uv$. The mean net count
toward $v$ is $\Delta c$, so the mean drop of $f$ along the walk is
\begin{equation}\label{eq:drop}
 f(i)-\E_i[f(X_\sigma)]=\sum_{uv\in E}\Delta c\,\Delta f .
\end{equation}
\textbf{The right side stays the same if we switch $c$ and $f$.} So if the values are the counts of another walk, we can switch the two walks.

On a trip from $a$ to $s$ let $c(u)=c_{as}(u)$ and $r=c(a)=\rho(a,s)$.
Using $f=c$ and $f=c^2$ gives $\sum(\Delta c)^2=r$ and
$\sum(c(u)+c(v))(\Delta c)^2=r^2$.

\textbf{Return time.} Each level between $0$ and $r^2$ cuts at least
$t$ watched edges. Each edge crosses levels of total length
$|\Delta(c^2)|$. Since $c(u)+c(v)$ counts the mean steps along $uv$
in both directions, Cauchy--Schwarz gives
\[
 tr^2\le \sum_{\rm watched}|\Delta(c^2)|
 =\sum_{\rm watched}(c(u)+c(v))|\Delta c|\le\sqrt{L_{as}r^2}.
\]
This proves \eqref{eq:return}.

\textbf{Removing edges.} Write $c_D,r_D$ for the same trip counts in a connected
subgraph $D$ containing $a,s$. Sum the drop of the original $c$ on this new trip.
Then $r=\sum_{uv\in E(D)}\Delta c_D\,\Delta c\le\sqrt{r_D r}$
by Cauchy--Schwarz. Thus removing edges can only raise $\rho$.

Now merge $a,s$ on the same side $D$ of a cut. Its positive weight
$\tau(G[D])\tau(G[D^c])/\tau(G)$ gains the factor $\rho_{G[D]}(a,s)/r\ge1$.
Indeed in both $G[D]$ and $G$, merging them turns the forests separating
$a,s$ in \eqref{eq:onemark} into spanning trees. Repeat for the other old targets.

\paragraph{Extra edges and tree cuts.}
The density bound $\alpha$ holds in $G'=G/S$ by expanding the supernode.
In any spanning tree let $c_a$ count the graph edges crossing the cut
of tree edge $a$. Delete the tree edges with $c_a\le\alpha$.
Every extra edge between components crosses a deleted cut. Within
a component retaining $s$ tree edges there are at most $(\alpha-1)s$
extra edges. Hence $X\le\sum_a b_a$ with $b_a=\min(c_a-1,\alpha-1)$.
For $c_a>1$,
\[
 \frac{b_a}{1-1/c_a}=b_a+\frac{b_a}{c_a-1}
 \le\min\{1+X,\alpha,2(\alpha-1)\},
\]
since $b_a\le X$ and the fraction is at most both $1$ and $b_a$.
Summing the savings $1-1/c_a$ and averaging over uniform trees gives
$F_{G'}(V')\le w$.

\paragraph{Counting arrivals.}
Until a stopping rule stops the walk let $c_u$ count mean departures per direction at $u$.
Let $A=\sum_{u\in S}c_u$, $z_x=\sum_{ux\ {\rm missing}}c_u$ and
$Z=\sum_{x\in S}z_x$, counting only missing core edges.
Each core neighbor $u$ sends us to $x$ an average of $c_u$ times.
So there are $A-c_x-z_x$ arrivals at $x$ from the core.
Summing over $x$ gives the stopwatch reading $qA-Z$.

On a trip from $s$ to $x\ne s$ in $S$, we never leave $x$ and
arrive there just once. If the arrival is from the core with probability
$p_x$, then $A=p_x+z_x$. Since $Z\ge z_x$,
\begin{equation}\label{eq:trip}
 L_{sx}=qA-Z\le q+(q-1)z_x.
\end{equation}
In a complete core this is at most $q$. The rest is what we pay for
visiting vertices that would have led straight to $x$.

\paragraph{The second bound in Lemma~\ref{lem:dense}.}
As before, take the longer direction, $L=L_{sx}\ge er$, with $r=\rho(s,x)$.
For $d=0$ use \eqref{eq:trip}. Otherwise complete the core at fixed counts. Each vertex $u$ then receives $A-kc_u$ more from the core than it sends back.
Consider the vertices with $kc_u<A$. Existing edges bring at most one net crossing into them, since every edge across this level in the whole graph carries flow downhill.
Each missing edge brings at most $|c_u-c_v|\le\min(c_u+c_v,r)$, so together they bring at most $D=\min(Z,dr)$.
But $x$ and $t$ of its core neighbors have counts adding up to at most one. Hence
\[
 (t+1)A-k\le\sum_{u\in S}[A-kc_u]_+\le1+D .
\]
Since $t<q$, $L=qA-Z$ gives $(t+1)L\le q(k+1+D)-(t+1)D\le q(k+1)+(q-t-1)dr$.
Substituting $r\le L/e$ gives $[k(t+1)-2d]L\le2e(k+1)$.

\paragraph{The time to sweep the core.}
With $r$ targets left, average \eqref{eq:trip} over the destination $x$. Fix the future walk and pick $x$ at random among them. A missing edge adds to $z_x$ only between the first visits to its two ends,
and only if $x$ is the second end, which has probability at most $1/r$. The mean count until the second end is at most $\delta$, so the average of $z_x$ is at most $d\delta/r$.
Thus the average wait and the sweep
on the stopwatch are bounded respectively by
\[
 B_r=\min\{K,q+(q-1)d\delta/r\},\qquad
 I_q=B_q+\sum_{r=1}^{q-1}\frac{B_r}{r+1}.
\]

\paragraph{Give the lost length to the clique.}
Let $r=\ell-w=\hat k-k$. Since $4n^3/27-\hat k^2w=(\hat k+n/3)(\hat k-2n/3)^2$, the hit on the shorter lollipop satisfies
\[
 \hat k(\hat k-1)w+w^2-\Theta=w^2+\frac{(\hat k-w)^2}4-\frac49\Bigl(\hat k+\frac n3\Bigr)z^2
 \le\frac{\hat k^2}3-\frac{\hat kz^2}2 .
\]
Indeed the last coefficient exceeds $\hat k/2$ by $4n/27-\hat k/18>8$.
With coefficient $\hat k/2+8$ the slack is $(\hat k-18z)^2/48$.

\textbf{Charge the sweep.} Since $X\le\alpha r$ and $\ell/e<1/18$,
$m/e\le1+\ell/e+r/q\le19\hat k/(18k)$. The two sweep bounds and
$\delta\le e/t^2<q/t$ give
\[
 e(Q_s(S)+\delta)\le\min\{2q^2,K(1+H_q)\}\le(2k/19)(k+9d/2).
\]
The first bound suffices for $d\ge4k$. Otherwise
$k(t+1)-2d>k^2/2-3d>k^2/4$, so by Lemma~\ref{lem:dense},
$K-k\le k^2(q-t)/(k(t+1)-2d)\le4d$.
Now use $1+H_q<2k/19$, which holds at $k=55$ and then for every larger $k$ by comparing increments.
Thus $m(Q_s(S)+\delta)\le\hat k^2/9+\hat kd/2$.

\textbf{Add up the losses.} The hit on the shorter lollipop exceeds $2mw-w^2$ by
$[2d+r(\hat k+k-3)-2X]w$, and
\[
 m(w+h)-h^2=2mw-w^2-(w-h)(m-w-h).
\]
Substituting in \eqref{eq:height} gives \eqref{eq:losses}.
The last two losses are not negative, since $2X\le kr$ and $h\le w<m/2$.

\textbf{Missing edges.} Completing the square in $z$, the first two losses are at least $2d(\hat k^2/4-d)/\hat k$. This is concave in $d$ and equals $\hat k(\hat k-4)/2$ at both $d=\hat k$ and $d=\hat k^2/4-\hat k$,
so it is too large in between. Since $\alpha>k/4+2$ gives $d<k(k-8)/4$, we must have $d<\hat k$.
Then the coefficient $2w-\hat k/2$ is positive. Otherwise raising $d$ to $\hat k$ could only lower the losses, but there they are too large.

\textbf{Shortcuts.} If $X>0$, the shortcuts cost at least $(\hat k-5)w$.
For $r\ge1$ use $2X\le kr$. For $r\le1$, $r\ge X/(1+X)$ gives
$k(2r-1)\ge kr(1-1/X)\ge2(X-1)$, hence
$r(\hat k+k-3)-2X\ge\hat k-6+(r-2)^2\ge\hat k-5$.
By the same square, $\hat kz^2/2+(\hat k-5)w\ge\hat k(\hat k-6)/2$.

\textbf{Branches.} So $X=0$ and $\hat k=k$. Unless the tree is a path from the supernode, $w-h\ge1$.
This costs at least $m-2w=e-\ell>k(k-5)/2$, again too large. What remains is $kz^2/2\le4k^2/9$.

\section{Missing edges and neighboring splits}\label{app:edges}

\paragraph{The wait at the leaf.}
Let $k\ge60$ and $1/3\le\eta\le2/3$. Then $H_q<(k-3)/12$ by checking $k=60$ and comparing increments. On $L$,
$R_v=\ell^2+2\eta+\kappa H_j<\ell^2+k^2/12<4k\ell/5$ by checking both endpoints in $\eta$.

\begin{proof}[Proof of Lemma~\ref{lem:missing}]
Let $\Delta$ mean the value on $G$ minus the value on $L$. Here
$2m>M=kq-2d>k(k-3)>\ell(k+2)$. Since $t>\alpha\ge k/2-1$,
Lemma~\ref{lem:dense} gives $\delta<4(k+1)/(k(k-4))<4/(k-5)$.

\textbf{Keep predicting on the intact graph.} The targets are $v$ and a nonempty set $J$ of ordinary vertices. Walk on $G$, but predict the final reading of the second clock as if no edge were missing,
adding the steps counted so far to the wait on $L$ from the same position with the same targets left. With $h>0$ ordinary targets left, the proof of Lemma~\ref{lem:prices} gives
\[
\begin{array}{c|cccc}
 &\text{Wait at an ordinary vertex}&\text{Extra at }a&\text{Saved by a new target}&\text{Cost of a step}\\ \hline
 \text{Before }v&r_h&\gamma_h&\gamma_h/h&0\\
 \text{After }v&\kappa H_h&2\eta&\kappa/h&1
\end{array}
\]
On $L$ a step does not change the prediction on average. So if $uw$ is missing, each departure from $u$ on $G$ raises the prediction on average by $1/\deg_G(u)$ times what the step to $w$ would have saved.
Thus $\Delta R_i$ is the sum of these savings over the missing edges in both directions, each counted as often as we leave $u$ in any one direction.

\textbf{New targets and steps.} In each row the step from $u$ to $w$ finds a target only between our first visits to $u$ and $w$.
So only one of the two directions can, and by then we have left $u$ in each direction at most $\rho(u,w)\le\delta$ times on average. After $v$ each step also costs one, against the saving.
Counting departures from one vertex as in Section~\ref{sec:cuts}, a sweep has at most $\delta H_q$ of them per direction, so these steps cost at most $2\delta H_q<\kappa\delta$.
Thus one missing edge adds at most $\tfrac45\delta$ and $\kappa\delta$ in the two rows, in magnitude.

\textbf{The extra wait at the attachment.} If $aw$ is missing, the step from $a$ saves the extra wait and the step from $w$ adds it. The extra wait only goes down within a row, so split it into layers
and count each layer until the extra wait falls below it. For a walk stopped there, switch with the trip from $a$ to $w$ in \eqref{eq:drop}.
The difference between its counts at $a$ and $w$ is the mean drop of $c_{aw}$, which lies between zero and $\rho(a,w)\le\delta$ everywhere.
So the two rows add at most $\tfrac45\delta$ and $2\eta\delta$.

\textbf{How often do we need the second row?} Only if work is left at $v$. For any random start, the same on both graphs, the error per missing edge is therefore at most
\[
 \delta\bigl[\tfrac85+(k+2)\Prob_G(\text{work is left at }v)\bigr],\qquad\text{since }\kappa+2\eta<k+2.
\]
From $v$ we only need the second row, so $|\Delta R_v|<(k+2)d\delta<5k$ and $R_v<\ell^2+k^2/12+5k\le\ell^2+k^2/6<k\ell$ on $G$.
If work is left at $v$, the walk leaves $v$ on average $\ell$ times on the way back to $a$. So from $i$ the probability is at most $c_J(i,v)/\ell=c_J(v,i)/\ell$ by reversal.
From a core start this is at most $\delta H_q/\ell$, and from stationarity it averages to at most $R_v/(2m\ell)<k/(2m)$. Both are below $1.1/(k+2)$, so
\textbf{the error per missing edge is below $3\delta$}.

\textbf{Add back the trip to the leaf.} For full cover add $R_i$ to the hit in
\eqref{eq:pathhits}. From a core start $\Delta C_i+2d\ell=\Delta h_i+\Delta R_i$. Again $R_v<k\ell<M-q$ excludes all other starts.
Before we hit $a$ the wait on $L$ is $q$ at every ordinary vertex, so a missing step into $a$ saves $q-1$ and any other saves $-1$.
We leave each vertex at most $\delta$ times per direction, so $|\Delta h_i|\le qd\delta$.
For stationarity, $\Cpi=M\ell+\E_\pi[h+R]$. Average the changes under $\pi_G$ and correct for the changed start.
On $L$ the mean of $h+R$ is below $2k$ by \eqref{eq:clockbounds} and $h_\pi<3k/2$, and its values in the core are below $1.1k$.
So deleting the two ends of each missing edge costs less than $4k/(2m)$ per edge, even after adding $\ell$ to each value.

\textbf{Several edges.} Under either starting rule the total error per edge is below
$(q+3)\delta+4k/(2m)<(4k+14)/(k-5)<5$.
For $d\ge2$ we have $2(d-1)\ell>5d$, so $C(G)<C(L)-2\ell$.

\textbf{One edge.} Now $\delta=2/(k-2)$. Apart from the change in $h$
the error is below $3\delta+4k/(2m)<10/(k-3)<1/5$.
Delete $ax$. Each departure from $x$ then adds $(q-1)/\deg_G(x)=1$ to the hit of $a$.
From an ordinary start we enter $a$ once, and so $x$ once on average since the two have the same core neighbors. So the hit gains two from $x$ and one from every other ordinary start.
All ordinary starts have the same $C_i$ on $L$, so $x$ is the unique worst start.
From stationarity the gain averages one over the core ends and zero on the path, which is $1-2\ell/(2m)$. The $\ell$ added to each deleted end absorbs the difference.
This proves \eqref{eq:deletion}. If we delete an edge between
ordinary vertices, $h$ cannot increase, so we gain at most
$1/5$. Deleting $ax$ gains more than $4/5$, so this loses to $A$.
\end{proof}

\paragraph{When the boxed number in \eqref{eq:split} is zero.}
Let $k\ge60$. The boxed number is zero from an ordinary start when $2\ell=k+2$, and from stationarity when $2\ell=k+1$. At either of these splits, compare the same $j\ge1$ ordinary targets.
Write $\Delta$ for the smaller clique's value minus the larger's.
By \eqref{eq:prices} and $\eta<r_j<4H_j/5$,
$(\kappa-4/5)H_j<\Lambda(\gamma_j-\eta)<\kappa H_j$.
\textbf{The same interval for the larger clique is strictly higher}, since
$k\Delta\eta=1+\eta'<3/2$ and $4/5<\kappa'-\kappa=1-2\Delta\eta<1$.
Replacing $\Lambda$ by $\Lambda'$ costs less than $H_j$ in the lower bound,
as $0<\Lambda-\Lambda'=k-\ell'\le\ell$ and $(\kappa-4/5)\ell<\Lambda$. Hence
\[
 (\kappa-2)H_j<\Lambda'(\gamma_j-\eta)<\kappa H_j
 <\Lambda'(\gamma'_j-\eta')<(\kappa+1)H_j.
\]
Thus $0<\Delta\eta-\Delta\gamma_j<3H_j/\Lambda'$.
Since $\Lambda'>k^2/2$ and $6H_j/k<(k-3)/(2k)<\eta'$, summing with weights $1/i$ gives
\[
 1/k<\Delta\gamma_j<\Delta\eta,\qquad
 H_j/k<\Delta r_j<\Delta\eta\,H_j<1/8 .
\]
If the larger clique gets an extra target, then $j\ge k-2$. Its gain in either quantity
is at most $\gamma'_{j+1}/(j+1)<(4/5)/(k-1)<1/k$ by Section~\ref{sec:prices}. Both differences therefore stay positive and can only
shrink. This settles the ordinary row, since the hits tie.

\textbf{Stationarity.} At $2\ell=k+1$ substitution gives
\[
 0<\Delta H_\pi=\frac{(k-1)^2(k^2-11k+3)}
 {3(k^2+1)(k^2+2k-1)}<\frac13 .
\]
The sign reverses exactly at $k=5,7,9$ among odd $k\ge5$, explaining
the exceptions at orders $8,11,14$.

Now use the actual numbers of targets. Since $r$, $\gamma$ and $(\ell^2+2\eta)/\kappa$ are all larger for the smaller clique, $\Delta R_\pi>0$.
For an upper bound let $u=\ell/(2m_0)=\eta/\kappa$. Averaging over edge ends gives
\[
 R_\pi=(1-u)r+u\gamma+uR_v=(1-u)r+u\gamma+\eta H+u(\ell^2+2\eta) .
\]
When $2\ell=k+1$, $r$ and $\gamma$ each lead by less than $1/8$. So does their weighted average, since $u$ is larger for the smaller clique and $\gamma\le r$.
Also $\Delta(\eta H)\le H_j\Delta\eta<1/8$, even with an extra target.
Since $2m_0\Delta u=1+2qu'<2$, we get
$2m_0\Delta(u(\ell^2+2\eta))<\ell(k+2\Delta\eta)+2(\ell'^2+1)<k^2+1=2m_0$.
This gives a lead below $1/3+1/8+1/8+1<8/5$.

\paragraph{The gap between the two hitting-time maximizers.}
Take $n=3p+1$, $k=2p$, $\ell=p+1$.
The intervals above give uniformly
$\gamma_j-\gamma'_j=\eta-\eta'+O(H_j/k^2)=3/(2k)+O(H_j/k^2)$.
Sum with weights $1/j$ up to $k-2$. Since $\gamma'_{k-1}=1/2+O(H_k/k)$,
the larger clique's extra target costs $1/(2k)+O(H_k/k^2)$. Thus
\[
 \Cmax(L(2p,p+1))-\Cmax(L(2p+1,p))
 =\frac{3H_{2p-2}-1}{4p}
  +O\left(\frac{\log^2 p}{p^2}\right)
 \sim\boxed{\frac94\,\frac{\log n}{n}} .
\]
For stationarity use $j=k-1$ and $j'=k$. Above,
the differences are $O(H_k/k)$ even after the extra target.
Only the two path terms survive. With $u=\ell/(2m_0)$,
$u(\ell^2+2\eta-\ell'^2-2\eta')\to1/2$ and $(u-u')(\ell'^2+2\eta')\to1/2$
since $2m_0(u-u')=1+2qu'\to2$.
Since $h_\pi/k\to7/6$, the correction in \eqref{eq:split} tends
to $3-2(7/6)-1=-1/3$. Hence
\[
 \Cpi(L(2p+1,p))-\Cpi(L(2p,p+1))=\boxed{2p-4/3+o(1)} .
\]

\section{The finite calculations}\label{app:finite}

\subsection{The two estimates for orders 9 to 99}
Write $Z_{\max},Z_\pi$ for bounds on the maximum and stationary mean of $Z_i$.
For $0\le h_-\le h\le h_+\le w$ let $j=\lceil h_-\rceil$.
Let $z=\min(h_+,m/2)$ and $\Gamma=z(m-z)$. Then $mh-H\le mh-h^2\le\Gamma$.

\textbf{Sum over edge ends twice.} For $s\in S$ let $f_s(i)$ be the expected number of times that we leave $i$ in each direction.
For the sweep, stop once we have covered $S$. For the tip, go from $s$ to $y$ and then back to $S$, and subtract $h$ from every count.
Let $L(s)$ be the sum of $f_s$ over the internal edge ends and $b(s)$ the sum over all edge ends.
\[
 \begin{array}{l@{\qquad}c@{\qquad}c@{\qquad}c@{\qquad}c}
 b(s)&u&v&\lambda&\text{Costs}\\ \hline
 C_s(S)&2e&2N&I_q&\Omega_{\max},\Omega_\pi\\[2pt]
 H(s,y)+H-2mh&2e-t&2(N-j)&K&M_{\max},M_\pi
 \end{array}
\]
Here $\lambda$ bounds $L$, and at most $u$ internal and $v$ exterior ends contribute positively.

Switch this walk in \eqref{eq:drop} with a walk from $i$ to its first entry $a_i$. The second never leaves a vertex of $S$, while the first starts and ends in $S$, so $f_s(i)=\E[f_s(a_i)]$.
For a start $i$ outside $S$ let $f_i=\E[f_{a_i}]$, and extend $L$ and $b$ in the same way. By reversal $f_s(z)=f_z(s)$ in the core, so $f_i(z)=f_z(i)$ everywhere.

For the tip $f_s(y)=0$, so by symmetry $f_y=0$ and $L(y)=b(y)=0$.
Then there is a path from $y$ to $S$ along which $L\le0$. Otherwise a walk from $y$ could stop at the first positive value, no later than at entry, and have a positive mean.
The same is true for $b$ and $f_s$. Since $j\le\operatorname{dist}(y,S)$, this removes $2j$ exterior ends, and at least $t$ internal ends at its last vertex.
Four edges supply $1,2,2,2,1$ exterior ends.

For the sweep $L\le I_q$ by Appendix~\ref{app:core}. For the tip, going to an independent copy of $a_y$ first can only add internal steps, so $L(s)\le K+\E[L(a_y)]=K+L(y)=K$.
Going back to $s$ closes either walk. It adds at most $K$ internal steps and makes all the counts equal, so $f_s\le(\lambda+K)/(2e)$. This gives the first of the bounds
\[
 \Pi=\lambda+v\,\frac{\lambda+K}{2e},\qquad
 \Pi_\pi=\min\left\{\Pi,\ \frac{(u+v)\lambda+v\,\Pi}{2m}\right\}.
\]
For the second, also sum $b$ over the edge ends where we start. By symmetry its internal part is the sum of $L$ over all edge ends, at most $(u+v)\lambda$.

For the tip write $M=M_{\max}=K+2(N-j)\delta$. For the sweep
we can also use $mQ_s(S)\le mq/t$. To recover ordinary time in
\eqref{eq:adjusted}, add the mean of
$\tfrac12(H_\pi(z)-H_\pi(s))=mr-H(z,s)$ for last discovery $z$
and $r=\rho(s,z)$. By \eqref{eq:return} this is at most
$mr-t^2r^2\le m^2/(4t^2)$ pointwise. Thus use $\Omega=\Omega_{\max}=\min\{\Pi,mq/t+m^2/(4t^2)\}$
in the sweep row, also in place of $\Pi$ inside $\Pi_\pi$.

\textbf{Before entry.} Compare \eqref{eq:race} for $B=V$ with $Z_i$. First suppose that a visit to $y$ counts only after we enter $S$. This matters only if we see $y$ first,
and then the extra walk is the round trip of Section~\ref{sec:sweep}. It contains every time we leave $y$ before entry, so it adds $2m\,c_{\sigma_S}(i,y)$ steps on average.
Thus for each cut with $i,y\in U$ we save $2m\beta$ on the hit, which has share $1-\theta$. If $y\in U$ but $i\notin U$ we save $m\beta$, since the tip is now required.
Together we save $mh$ plus $(1-2\theta)m\beta$ whenever $i,y\in U$.
From stationarity the extra saving averages $(1-2\theta)H/2$ since $\pi(U)=D/(2m)$.

\textbf{After entry.} For \eqref{eq:direct} use $Q_s(S)\le q/t$.
For \eqref{eq:race} a trip from the core to the tip costs at most $2mh-H+M$.
From the tip a fresh sweep costs at most $H+\Omega$ and a fresh cover
at most $H+\Omega+2m(w-h)$ by \eqref{eq:ordinary}.
If the tip comes first $H$ cancels. Otherwise use $mh-H\le\Gamma$.
The bounds beyond $Z_\mu$ for $\mu=\max,\pi$ are therefore
\[
 \begin{aligned}
 \eqref{eq:direct}\quad&\Gamma+mq/t+M_\mu/2,\\
 \eqref{eq:race}\quad&(1-\theta)M_\mu+\theta\Omega_\mu-(1-2\theta)\one_{\mu=\pi}h_-^2/2\\
 &+\max\{\Gamma+\theta M,\ mw+\Omega-\theta(2mh_-+\Omega)\}.
 \end{aligned}
\]
As on the path, make the two remainders equal if we can. Otherwise pay the
largest share allowed for the sweep. Thus let
\[
 \theta=\min\left\{\frac12,\ \frac{mw+\Omega-\Gamma}{2mh_-+\Omega+M}\right\}.
\]
The same share works for both starts.

\textbf{Exterior payment.} Let $R=[2N-1]_+$. Since $1\le D\le R$ for each cut,
$Z_{\max}=w\max\{m,R\}$ suffices. From stationarity we save $D(m-D)\beta/(2m)$ on average, with
$D(m-D)\ge R+(e-N)D$ by $(D-1)(R-D)\ge0$.
The tip cuts contribute $H-h$ to $\sum(D-1)\beta$, so this sum lies
between $h_-[h_--1]_+$ and $(R-1)w$. Taking the smaller saving and using $F_{G'}(V')\le w$ gives
\[
 Z_\pi=mw-\frac{Rw+\min\bigl\{(e-N)(w+h_-[h_--1]_+),\ (e-N)Rw\bigr\}}{2m}.
\]
Both bounds vanish for $N=0$.

\paragraph{The finite calculation.}
First try $2mW$ from Section~\ref{sec:large}. With $r=\rho(i,y)\le F_G(V)\le W$,
\eqref{eq:ordinary} and \eqref{eq:tel} give the sharper
$C_i(V)\le mW+mr-H(y,i)\le mW+r(m-r)$ by \eqref{eq:return}.
Maximize over $0\le r\le W$. For trees this gives $5(n-1)^2/4$, and direct calculation shows that $5(n-1)^2/4<\Theta_\pi\le\Theta_{\max}$.
Since \(1<\alpha\) and \(m\le\alpha(n-1)\), check \(3\le k\le n\),
\(0\le d<\binom q2\), \(0\le X\le(\alpha-1)\ell\). Next try $2mw+\Omega$.
Enter and sweep the core. By \eqref{eq:ordinary} each cut costs at most $2m\beta$, even on entry.

For the remaining $26{,}333$ choices of $k,d,\ell,X$, use every integer value of $h$ from zero
to $\ell$ when $X=0$. Omit $\ell$ if $\ell>0$ and $d\le1$, since
then the entire exterior is one path and we compare that family
separately. For $X>0$ cover $[0,w]$ by unit intervals clipped at $w$.
In each interval try \eqref{eq:race} and then \eqref{eq:direct}, requiring
the same estimate to prove both strict comparisons. Subdivide the
$36$ unresolved intervals at multiples of $1/(2m)$. All $1{,}030$ resulting
intervals pass in \texttt{core\_comparison.py}.

\subsection{Solving for the small cases}
If we start on a target, we can remove it for free. Otherwise take
a step. In increasing order of the number of targets, start with
$C_i(\varnothing)=0$ and solve
\[
 \begin{aligned}
 C_i(A)&=C_i(A\setminus\{i\}) &&(i\in A),\\
 \deg(i)(C_i(A)-1)&=\sum_{j\sim i} C_j(A) &&(i\notin A).
 \end{aligned}
\]
The solution is unique. The difference of two solutions is zero
on the targets and equals its neighbor average elsewhere. Its maximum
and minimum therefore occur on the targets.

\textbf{Through eight.} Solve for all nonempty sets on each connected
graph. Generate the graphs up to isomorphism from one vertex, each
time adding a vertex with every possible nonempty neighborhood.
Deleting a leaf of a spanning tree shows completeness. Take the
maximum over starts or average with the stationary weights, then
maximize over sets of each size. Record every attaining graph and
the full-cover starts. For the non-lollipop comparison exclude
every lollipop before comparing. This gives the small tables and
the exception at eight directly.

\textbf{From nine through 99.} Proposition~\ref{prop:finite} leaves just
two families. On a lollipop with a tail Section~\ref{sec:race} leaves
ordinary targets with or without the leaf, and any targets left over can go anywhere. A clique needs just
one target set per size by symmetry.

For the second family require full cover. This amounts to visiting
the leaf and all core vertices except the attachment. Test both positions
of the deletion for $4\le k<n$. Check the winning splits and starts,
and that even the winning full covers in this family fall strictly
below the winning single hits under the same starting rule.
Hence monotonicity excludes every non-lollipop for every number of targets.

For both families use the same first-step equations as above. Group
ordinary vertices with the same target and deletion status and solve
along the path by stopping at the first endpoint reached.
For the intact family compare all numbers of targets, including the stationary
one-target exceptions at 11 and 14. Once the targets force full cover,
adding more does not change the value.

The two calculations use \texttt{all\_eight.py} and
\texttt{family\_targets.py}, respectively, with exact arithmetic.
At seven and eight we obtain stationary
singleton maxima \(517/12\) and \(2175/34\).
At orders three through five the single-target maxima are \(4,9,18\)
from a worst start and \(5/2,57/8,14\) from stationarity. With two
or more targets, choose both ends of the path to attain the full maximum.
Only the path attains it, with \(5,11,20\) steps from a worst start and \(9/2,31/3,37/2\)
from stationarity.
At six the maxima reach their final values by the fourth target.
\[
 \begin{array}{c@{\quad}rrrr}
  r&1&2&3&4\\ \hline
  \text{Worst}&31&319/10&3081/95&3081/95\\
  \text{Stationary}&421/16&29&44191/1520&59039/1995 .
 \end{array}
\]

\end{document}